\pdfoutput=1
\documentclass[11pt]{extarticle}
\usepackage{andreas}

\usepackage{tikz}
\usetikzlibrary{arrows.meta}
\definecolor{REblue}{RGB}{0,38,118}
\definecolor{AIorange}{RGB}{255,140,0}

\newcommand{\floatnotes}[1]{\par\vspace{4pt}{\small\justifying\textit{Notes:} #1\par}}


\title{\textbf{Structural Macroeconomics with AI Agents}}

\addauthor{Antonio Coppola}{Chicago Booth}{antonio.coppola@chicagobooth.edu}{https://www.antoniocoppola.org}
\addauthor{Andreas Schaab}{UC Berkeley}{schaab@berkeley.edu}{https://andreasschaab.com}
\acknowledgments{This research was supported in part by the Pythia computing cluster at the University of Chicago Booth School of Business. We thank seminar participants at UC Berkeley for helpful comments and suggestions. We also gratefully acknowledge financial support from the Stanford Leadership Institute. }
\makeauthors

\date{November 2026}

\graphicspath{{figures/}}

\newcommand{\xAiDropAllRising}{19.3}
\newcommand{\xAiDropAllToday}{18.4}
\newcommand{\xAiDropLongLong}{22.9}
\newcommand{\xAiDropLongToday}{32.3}
\newcommand{\xAiDropPerTenAll}{4.7}
\newcommand{\xAiFallFalling}{8.8}
\newcommand{\xAiFallFlorida}{10.7}
\newcommand{\xAiFallHigher}{18.4}
\newcommand{\xAiFallLong}{13.1}
\newcommand{\xAiFallLower}{13.2}
\newcommand{\xAiFallShort}{15.8}
\newcommand{\xAiJobLossLong}{14.9}
\newcommand{\xAiJobLossToday}{11.7}
\newcommand{\xBenefitsToday}{1.06}
\newcommand{\xDataFallFlorida}{11.6}
\newcommand{\xDataFallHighest}{18.1}
\newcommand{\xDataFallLowest}{8.7}
\newcommand{\xLevelHigher}{0.37}
\newcommand{\xLevelLower}{0.22}
\newcommand{\xLevelToday}{0.29}
\newcommand{\xRay}{0.33}
\newcommand{\xReDropLongLong}{7.8}
\newcommand{\xReDropLongToday}{8.7}
\newcommand{\xReDropPerTenAll}{1.4}
\newcommand{\xSlumpAiRunOutLongerTwelve}{0.20}
\newcommand{\xSlumpAiSpentHigherTwelve}{0.45}
\newcommand{\xSlumpAiSpentLongerTwelve}{0.55}
\newcommand{\xSlumpCost}{244}
\newcommand{\xSlumpReKeptSpentHigherTwelve}{0.23}
\newcommand{\xSlumpReKeptSpentLongerTwelve}{0.15}
\newcommand{\xSlumpReRunOutLongerTwelve}{0.05}
\newcommand{\xSlumpReSpentHigherTwelve}{0.24}
\newcommand{\xSlumpReSpentLongerTwelve}{0.16}
\newcommand{\xSlumpUnemployedPeak}{5.0}
\newcommand{\xSlumpUnemployedStart}{3.0}
\newcommand{\xSuppAiLow}{0.46}
\newcommand{\xSuppAiMax}{0.34}
\newcommand{\xSuppAiMin}{0.24}
\newcommand{\xSuppAiUntreatedMax}{0.36}
\newcommand{\xSuppAiUntreatedMin}{0.31}
\newcommand{\xSuppDataA}{0.42}
\newcommand{\xSuppDataE}{0.27}
\newcommand{\xSuppDataLow}{0.42}
\newcommand{\xSuppReLow}{0.06}

\begin{document}

\maketitle
\thispagestyle{empty}
\setcounter{page}{0}

\begin{abstract}
\noindent

We propose a method for estimating and simulating dynamic structural models in which the rational-expectations decision rule is replaced by the forward pass of a pre-trained large language model. We consider a calibrated two-asset life-cycle model of consumption and saving with unemployment risk. We hold the economic environment and estimation targets strictly fixed, while replacing the optimizing policy of a rational household with that of a frozen, pre-trained language model, which we call an \textit{AI agent}. We benchmark the resulting estimation against the model's rational-expectations solution. Frontier language models match standard life-cycle and cross-sectional untargeted moments, while jointly reproducing a set of empirical consumption puzzles that the rational benchmark misses. These include the spending cliff at unemployment-benefit exhaustion, large marginal propensities to consume out of large windfalls, excess sensitivity to anticipated payments, source-dependence of consumption behavior, and widespread pre-retirement withdrawals from retirement accounts. We show that AI agents are able to match these empirical regularities simultaneously in a single calibrated economy disciplined only by static balance-sheet moments, with no parameters or prompts fit to any of the spending responses. We apply the model to evaluate counterfactual reforms to the design of social insurance, a setting where the rational model's poor empirical fit to the governing empirical moments limits its applicability.

\end{abstract}

\vspace{8mm}

\vspace{2mm}

\newpage

\section{Introduction}\label{sec:introduction}

A major goal of building economic models is to answer counterfactual questions: what would happen under a policy that has not been tried? Answering such questions requires a structural model that separates the economic environment from the decision rules mapping states into actions, and since \citet{LucasCritique1976} and \citet{LucasSargent1979}, macroeconomics has most often derived those decision rules from intertemporal optimization under rational expectations. A structural model's counterfactual predictions, however, are only as good as its microeconomic description of how agents behave on the margins affected by the policy (\citealt{Marschak1953}), hence the desire to write down and estimate models that provide an accurate quantitative fit to empirical decision rules. In household consumption, the setting that we focus on in this paper, rational-expectations models have been successful in matching many aspects of the data, but nonetheless they tend to miss a stubborn set of empirical regularities. For example, the rational model that we estimate in this paper fails to capture the empirical dynamics of spending during unemployment benefits, which in turn makes it hard to rely on the model to answer questions about the design of social insurance policies. Meanwhile, recent work has shown that pre-trained large language models (LLMs) can provide accurate predictions of human decisions in certain contexts, including in newly designed experimental settings outside of the models' training sets \citep{horton2023homosilicus}, although on their own, they lack the constraints and structure needed for counterfactual analysis.

This paper develops and evaluates an alternative approach to modeling dynamic household decisions, which combines the behavioral fidelity of decision rules simulated using language models with the discipline of quantitative structural macroeconomics. We study a setting in which we hold the economic environment strictly fixed. The state variables, information set, and constraints are all identical to those in the standard macroeconomic framework. We replace only the decision rule that maps states into consumption and savings decisions. In place of the policy function that solves the household's Bellman equation, we use the forward pass of a frozen, pre-trained language model. We refer to the resulting decision-maker as an \emph{AI agent} and we study its behavior when embedded into a fully specified, calibrated structural model. Placing the language model inside an explicit formal environment serves two key purposes. First, specifying budget constraints and state transitions is necessary to aggregate microeconomic choices into macroeconomic outcomes. Second, a central goal of our approach is to minimize researcher degrees of freedom: fixing the environment in equations leaves little room for arbitrary prompt choices, placing discipline on what \citet{Sargent1993} referred to as the ``wilderness'' of unconstrained departures from rational expectations, and it lets us estimate and evaluate the resulting economy with the same quantitative discipline as a standard structural model.

We carry out our analysis within a canonical incomplete-markets, life-cycle partial equilibrium model of consumption and saving \citep{Carroll1997, KaplanViolante2014, AguiarBilsBoar2025}. The structural environment is the same as in the two-asset model of  \cite{KaplanViolante2014}, augmented with unemployment risk and unemployment insurance as in \cite{GanongNoel2019}. We work within this environment since it is a workhorse benchmark that already reconciles high empirical marginal propensities to consume with aggregate wealth: the puzzles that we study therefore are the ones that persist even in the best rational expectations frameworks. We evaluate the resulting economy using the same calibration and out-of-sample evaluation standards as we apply to the rational benchmark. We provide evidence that on dimensions where the rational model fits untargeted life-cycle and balance-sheet data well, the AI economy in general does no worse. At the same time, in the same calibration, the AI economy jointly accounts for a series of consumption puzzles where the rational benchmark tends to fail, including behavior around benefit exhaustion, large windfalls, anticipated payments, source-dependent transfers, and early retirement withdrawals. It does so in a single economy that is estimated once on static balance sheet moments only, with no parameters or prompts fit to these spending patterns themselves, and held fixed from one puzzle to the next.

Specifically, we evaluate these two approaches against a series of consumption regularities that typically require tailored frictions to rationalize. Households cut spending sharply in the month their unemployment benefits expire, even though the expiration date is known beginning from the day of job loss \citep{GanongNoel2019}. They wait for predictable payments to arrive before spending them \citep{Kueng2018} and spend a large share of large windfalls rather than locking them into illiquid assets \citep{FagerengHolmNatvik2021}. Their total spending depends on whether a small transfer expires or loses value in way that is inconsistent with the fungibility of money \citep{BoehmFizeJaravel2025}, and they pay penalties to withdraw from retirement accounts across the income distribution even in ordinary years \citep{ArgentoBryantSabelhaus2015}. We document that frontier language models jointly reproduce all of these empirical regularities within a single calibrated economy. Matching these behavioral responses ultimately allows us to then use the AI economy to evaluate counterfactuals concerning the design of social insurance policies that one might normally shy away from in the rational expectations benchmark, precisely because of the model's poor fit against observables in these dimensions: for example, a researcher might not trust the evaluation of an extension of unemployment benefits produced using a model in which spending is flat around benefit expiry.

Embedding AI agents inside an explicit structural environment differs in kind from standard approaches to bounded rationality in macroeconomics. Existing behavioral macro models retain intertemporal optimization and typically add a specific parametric friction, such as present bias or cognitive discounting, tailored to a subset of empirical patterns that are not explained by the rational model. Even models with rich frictions, however, face trade-offs in explaining these various consumption puzzles jointly. An AI agent instead replaces optimization itself with an entirely different heuristic learned from a large corpus of human language and through the model's training, which we apply without fine-tuning the models for our specific application.

Our analysis proceeds in three steps. First, we fix the economic environment and specify the rational and AI decision rules. Since the two economies share an identical environment and differ only in the decision rule, differences in behavior are attributable to the rule rather than to what the household sees or can do. We solve the rational household's dynamic optimization program globally on a grid. In the AI economy, we present the same environment to a panel of frontier language models in natural language. We evaluate the resulting policy functions using two different approaches, which we show are consistent with one another. Our primary approach presents the models with discretized states on a grid and records each model's stated consumption and savings choices at each of the grid points. We also perform a set of online evaluations, where we simulate the complete lifecycle of a household one period at a time, and we query the model for the same consumption and savings choices in each period. We show that the grid decisions in general closely match these period-by-period simulations when evaluated at the equivalent states. The resulting decision rule is given by the average model behavior, using an equal-weighted mixture of the responses from the different pre-trained models.\footnote{We use multiple pre-trained frontier models so as to abstract from the idiosyncratic properties of any one model. The equal weights across models are fixed in advance and not estimated from the data, so that they are not free parameters.} While there is heterogeneity in the magnitude of the behavioral responses among individual models, across our exercises we find that different models tend to depart from the rational benchmark consistently in the same direction.

Second, we structurally estimate both economies. Directly measurable primitives of the economy (such as demographics, asset returns, taxes, earnings, and unemployment hazards) are calibrated outside the model and held identical in both economies. The remaining parameters are estimated using the simulated method of moments on a set of five balance-sheet targets from the Survey of Consumer Finances (SCF). Because behavioral environment parameters such as the fixed cost to make a transfer to the illiquid asset account and the borrowing rate are identified only through household choices, we estimate them conditional on each decision rule. We estimate a total of five parameters in the rational economy and three in the AI economy (so that the AI economy estimation is over-identified). The set of estimated parameters is larger for the rational expectations economy because it includes preference parameters, while these are absent in the AI economy since the AI agents do not have an explicit utility function. The AI economy instead mixes two different prompts, one where we instruct the agents to simulate the decisions of a typical US household and one where we instruct them to simulate an impatient household. The mixture probability across the two prompts (i.e., the relative weight that gets placed on the typical vs.\ impatient prompts) is estimated from the data. This provides a degree of freedom that mimics the role of preference parameters in the rational expectations benchmark.

Third, we test both estimated economies out of sample on data not used in the estimation. We begin with untargeted life-cycle and cross-sectional moments. Where the rational economy fits the data, the AI economy tends to fit similarly, matching working-life consumption profiles, saving rates by income, and mean net worth, as well as the level and concavity of the marginal propensity to consume out of transitory income \citep{JohnsonParkerSouleles2006, FagerengHolmNatvik2021}. The AI model fits the data better on two untargeted moments that the rational model misses: it reproduces the steep decline of the share of households that is hand-to-mouth with illiquid wealth in the SCF, and it matches the dispersion of retirement wealth conditional on lifetime earnings in the Panel Study of Income Dynamics. Conversely, the AI economy performs somewhat worse on partial insurance against permanent income shocks.

We then assess how well each of the two economies fits the consumption puzzles that we study. We apply the empirical design of each published study within both economies and compare the outcomes with the data. Around unemployment spells, monthly spending at benefit exhaustion falls by $14.6\%$ in the AI economy, matching the $13.2\%$ drop in the data against $1.5\%$ in the rational economy, along with the empirical gradient across levels of liquid wealth. On windfalls, the AI economy matches the rational model where the rational model fits the data well, spending $0.26$ of an unexpected $\$500$ rebate in the quarter of arrival (versus $0.22$ in the rational economy and $0.24$ in the data) and matching the five-year spending path of lottery winners, while also capturing two responses the rational model misses: spending $0.33$ of windfalls above $\$8{,}300$ in the first year (versus $0.51$ in the data and $0.05$ in the rational economy) and $0.25$ of an anticipated dividend in the quarter of receipt (versus $0.26$ in the data, in the context of the Alaska dividend, and $0.03$ in the rational economy). On transfer design, the AI models show a significantly higher marginal propensity to consume out of small transfers provided through a separate account that is earmarked to expire or lose value over time, consistent with mental accounting explanations. On early retirement withdrawals, high-income AI households withdraw both after income drops ($14\%$ versus $26\%$ in tax data and $4\%$ in the rational economy) and in normal years ($12\%$ versus $11\%$ in the data and $0.3\%$ in the rational economy). We pair each of the puzzles with exercises where we use natural language to directly elicit the AI agents' beliefs, plans, and reasons for their decisions. We show, for example, that the unemployed AI agents accurately recall the stated job-finding hazards and benefit rules, yet they fail to smooth consumption ahead of benefits exhaustion.

These three steps complete our structural approach, and we then put the disciplined model to use on a policy counterfactual where the rational benchmark is ill-suited because it misses the governing empirical moment: the design of unemployment insurance. We first show that the AI economy reproduces the response of spending to observed changes in benefits, including the federal supplements of 2020 and 2021, which the rational economy largely misses. We then use the model to assess the outcomes from different budget-neutral schedules that vary the length (4 to 12 months) and slope of benefits, and we ask how a longer versus a higher benefit of equal cost would compare during a twelve-month slump. The two economies come to opposite conclusions about which design of unemployment benefits supports household spending more. For the same budget, raising benefits increases spending by more than extending them in the rational economy, whereas extending benefits increases spending by more in the AI economy, because it pays the long-term unemployed, whose spending has fallen the most. Since the AI agents have no explicit preferences, one limitation is that this counterfactual analysis is purely positive (it allows us to make predictions for spending but does not speak to welfare), but nonetheless it provides an example of how this approach can be used for analyzing policies.

To summarize, our contribution is twofold. Methodologically, we show how a large language model can be embedded as a decision rule inside a dynamic structural model, and we introduce an approach to estimate such an economy. Substantively, we provide evidence that frontier AI models are able to jointly reproduce the consumption regularities that have motivated behavioral departures from the permanent-income hypothesis. Clearly, this approach to integrating AI agents in structural models also raises a number of important questions and challenges. The fit of the AI economy remains imperfect along several dimensions of the data: for example, the AI agents tend to under-use balance-sheet borrowing during unemployment, and they overshoot the spending drop at initial job loss compared to real households. Importantly, there remains an open question as to whether the AI agents' ability to accurately simulate human decision rules generalizes to \textit{ex novo} policy regimes (e.g., situations that are further away from those that the models may have observed through their training corpora). Addressing this question calls for pairing AI-agent models with pre-registered human laboratory and field experiments to probe for generalization ability directly along the behavioral margins that are relevant for macroeconomic analysis.

\paragraph{Related literature.}
Our paper relates to several literatures. First, we build on the incomplete-markets theory of consumption and related empirical work. The permanent-income and life-cycle hypothesis \citep{Friedman1957, Hall1978} is rejected in the data on many margins. The incomplete-markets, buffer-stock model adds uninsurable income risk, precautionary saving, and borrowing constraints to deliver a concave consumption function and an MPC that is high near the constraint and falls with wealth \citep{Deaton1991, Carroll1997, Zeldes1989}. The two-asset framework of \citet{KaplanViolante2014} and its extensions \citep*{KaplanViolanteWeidner2014, KaplanMollViolante2018, KaplanViolante2022} reproduce high average MPCs jointly with aggregate wealth. Even against this benchmark, a set of {consumption puzzles} remains and motivates our analysis. The marginal propensity to consume out of transitory income is large, concave in windfall size, and persistent over a year or more. In the data, MPCs also show substantial heterogeneity that is only weakly explained by household balance sheets, and they remain large even among the liquid-wealthy \citep*{JohnsonParkerSouleles2006, Auclert2019, FagerengHolmNatvik2021, AuclertRognlieStraub2024, Kueng2018}.\footnote{
	For the evidence from rebate and stimulus episodes, see \citet{ShapiroSlemrod2003, AgarwalLiuSouleles2007, Sahm2010, BrodaParker2014, ParkerSoulelesJohnsonMcClelland2013, BoehmFizeJaravel2025}; \citet{JappelliPistaferri2010, JappelliPistaferri2014} survey the evidence. Additional work on the empirical properties of estimated MPCs includes \cite*{Christelis2019, Bunn2018,FusterKaplanZafar2021,CrawleyKuchler2023,LewisMelcangiPilossoph2024, GanongGreigNoelSullivanVavra2024}. We also connect to the quantitative life-cycle literature, as in \cite*{GourinchasParker2002, CoccoGomesMaenhout2005, DeNardi2004, Lockwood2018, Choukhmane2024}.
}
Consumption is {excessively sensitive} to anticipated income \citep{CampbellMankiw1989, Souleles1999} but also excessively smooth for permanent shocks \citep{CampbellDeaton1989} and it falls discretely at predictable events including the exhaustion of unemployment benefits \citep{GanongNoel2019} and at the transition to retirement \citep*{BanksBlundellTanner1998, BernheimSkinnerWeinberg2001}. Additionally, it depends on the {source and the label} of income \citep{HastingsShapiro2013}.\footnote{
	On anticipated income more broadly, see also \citet{Hall1978, Flavin1981, Parker1999, Stephens2003, Shea1995}. Additional work on the excess drop at job loss relative to partial insurance includes \citet{Gruber1997, Chetty2008, CardChettyWeber2007, KolsrudLandaisNilssonSpinnewijn2018}. \citet{AguiarHurst2005} and \citet{Hurst2008} analyze retirement and home-production confounds. \citet{Hsieh2003} finds that the same households who fail to smooth small tax refunds do smooth large, salient dividend payments.
}

Second, our approach connects to the literature on behavioral relaxations of rational expectations, which add calibrated frictions to an optimizing agent such as present bias \citep*{Laibson1997, LaibsonMaxtedMoll2025}, rational inattention and sticky information \citep*{Sims2003, MackowiakWiederholt2009, MankiwReis2002}, diagnostic and extrapolative expectations \citep*{bordalo2018diagnostic, GreenwoodShleifer2014}, and sparsity or cognitive discounting \citep{Gabaix2014, Gabaix2020}.\footnote{\citet{Moll2026} gives an overview of the difficulties that rational expectations pose in heterogeneous-agent settings. Related models include those with mental accounting \citep{ShefrinThaler1988}, inattentive consumers and noisy information \citep{Reis2006, Woodford2003ick}, as well as near-rationality models \citep{AkerlofYellen1985, Cochrane1989}.  \citet{Maxted2024} gives a continuous-time treatment of present bias.
}

Third, we contribute to the recent literature on large language models as economic decision-makers, which treats a language model as an implicit computational model of a human that can be endowed with preferences and information \citep{argyle2023outofonemany, horton2023homosilicus,ManningHorton2026}. This literature evaluates AI agents against human or axiomatic benchmarks. For example, approaches have included replicating surveys and laboratory experiments, testing expected utility and revealed-preference axioms, and eliciting macroeconomic and financial expectations \citep{bybee2023ghost, hansen2025spf, faria2024inflation, NagelTsengXiu2026}.\footnote{
	On simulated human samples in the social sciences, see also \citet{aher2023turingexperiments, manning2024automated, park2023generativeagents, CharnessJabarianList2025,GraeberRoth2026}; on synthetic investors, \citet{FedykKakhbodLiMalmendier2024, HePastor2026}. A parallel literature uses language models and related AI approaches as a {tool} for research rather than an object of study \citep{korinek2023genai, clayton2026optimal, ChettyFogelKatzNorayPorterReisinger2026}.
}
Across this literature, the environment is typically static or reduced-form, and the benchmark is human behavior or a rationality axiom rather than the solved optimum of a quantitative dynamic model. We embed a frozen language model as the decision rule of a household inside a calibrated, dynamic consumption-savings model, solve the same model under rational expectations, and compare the two while holding the environment fixed.%

\section{Model}\label{sec:model}

This section presents a two-asset life-cycle model of household consumption behavior. The household block is as in \cite{KaplanViolante2014}, with unemployment risk and unemployment insurance as in \cite{GanongNoel2019}. Our exposition separates \textit{economic behavior} from the \textit{environment} in which agents make decisions. Section~\ref{sec:model_environment} presents the environment. Sections~\ref{sec:model_rational} and \ref{sec:model_AI} then introduce two benchmarks of economic decision-making: rational expectations and AI.

\subsection{Environment}\label{sec:model_environment}

Time is discrete and indexed by $t$. The economy is populated by a unit mass of households indexed by $i \in [0, 1]$. Households face idiosyncratic uncertainty, but there is no aggregate uncertainty.

\paragraph{Demographics.}
Household $i$'s age at date $t$ is denoted $j_{it} \in \{1, 2, \ldots, J\}$. Households enter working life at age $1$, retire at age $J^w + 1$ and die deterministically after age $J = J^w + J^r$.

\paragraph{Earnings.}
During working life, household $i$ earns income given in logs by
\begin{equation}\label{eq:earnings}
	\log y_{it} = \chi(j_{it}) + \eta_{it} + z_{it},
\end{equation}
where $\chi(j_{it})$ captures the age-profile of earnings that is common across households, $\eta_{it}$ is a persistent component of earnings, and $z_{it}$ is the household's labor-market status. Together, $\eta_{it}$ and $z_{it}$ represent the sources of idiosyncratic earnings risk. They evolve according to an exogenous transition kernel given by
\begin{equation}\label{eq:kernel}
	(\eta_{i,t+1}, z_{i,t+1}) \sim \mathcal T_t(\cdot \mid j_{it}, \eta_{it}, z_{it}).
\end{equation}
After retirement, household $i$ receives a pension $y_{it} = p(\eta_{it})$ that depends on its persistent earnings component at retirement.

\paragraph{Assets.}
Households trade a liquid and an illiquid asset. Household $i$'s liquid and illiquid asset holdings at date $t$ are denoted $b_{it}$ and $a_{it}$. One unit of the liquid asset at date $t+1$ costs $q^b_t(b_{i,t+1})$ at date $t$. This price is lower when the household borrows, so that the interest rate on debt exceeds the interest rate on savings. One unit of the illiquid asset costs $q^a_t$. Household $i$ moves $d_{it}$ from its liquid into its illiquid account, where $d_{it} < 0$ denotes a withdrawal. Any transfer $d_{it} \neq 0$ incurs a fixed cost $\kappa$. In addition, household $i$ makes an automatic retirement contribution into its illiquid account. This contribution is a share $\psi(z_{it})$ of after-tax income and does not incur the fixed cost.

\paragraph{Budget constraints.}
Household $i$'s liquid holdings evolve according to the flow budget constraint
\begin{equation}\label{eq:budget_constraint}
	\underbrace{q^b_t(b_{i,t+1}) b_{i,t+1}}_{\text{saving or debt}}
	= b_{it} + \underbrace{(1 - \psi(z_{it})) T(y_{it})}_{\text{take-home income}}
	- \underbrace{(1+\tau^c) (c_{it} + h_{it} - \zeta a_{i,t+1})}_{\text{cash spending}}
	- \underbrace{d_{it} - \kappa \mathbb 1\{d_{it} \neq 0\}}_{\text{transfer, fixed cost}},
\end{equation}
where $c_{it}$ denotes nondurable consumption, $h_{it}$ housing services, $T(\cdot)$ after-tax income and $\tau^c$ a consumption tax. Illiquid holdings provide housing services $\zeta a_{i,t+1}$, so that the household pays rent only on the difference $h_{it} - \zeta a_{i,t+1}$, and rents out the excess when the difference is negative. Illiquid holdings evolve according to
\begin{equation}\label{eq:budget_illiquid}
	q^a_t a_{i,t+1} = a_{it} + \psi(z_{it}) T(y_{it}) + d_{it}.
\end{equation}
Households also face borrowing constraints given by
\begin{equation}\label{eq:borrowing_constraint}
	b_{i,t+1} \geq \underline b(j_{it}, \eta_{it}, z_{it})
	\qquad \text{and} \qquad
	a_{i,t+1} \geq 0.
\end{equation}
The borrowing limit $\underline b(\cdot)$ depends on age and earnings states. We refer to equations \eqref{eq:earnings} -- \eqref{eq:borrowing_constraint} as the environment $\mathcal E$ agent $i$ faces.

\subsection{Rational Expectations}\label{sec:model_rational}

This subsection describes the behavior of rational agents. A rational agent $i$ has recursive preferences, observes all information, forms beliefs that coincide with the objective transition kernel, and maximizes lifetime utility subject to \eqref{eq:earnings} -- \eqref{eq:borrowing_constraint}.

\paragraph{Preferences.}
The lifetime utility of a rational agent $i$ is defined recursively by
\begin{equation}\label{eq:preferences}
	V_{it} = \Big[ (1-\beta) u(c_{it}, h_{it})^{1-\sigma}
	+ \beta \mathbb E_t \big[ V_{i,t+1}^{1-\gamma} \big]^{\frac{1-\sigma}{1-\gamma}} \Big]^{\frac{1}{1-\sigma}},
\end{equation}
where $u(c, h)$ aggregates nondurable consumption and housing services, $\beta$ is the discount factor, $\gamma$ governs risk aversion, and $1/\sigma$ is the elasticity of intertemporal substitution \citep{EpsteinZin1989}. After age $J$, the continuation value is $\Phi(b_{i,t+1} + a_{i,t+1})$, where $\Phi(\cdot)$ is a warm-glow bequest motive.

\paragraph{Recursive representation.}
We focus on a stationary environment with $q^b_t(\cdot) = q^b(\cdot)$, $q^a_t = q^a$ and $\mathcal T_t(\cdot) = \mathcal T(\cdot)$. Agent $i$ can be uniquely associated with her states $s_{it} = (j_{it}, b_{it}, a_{it}, \eta_{it}, z_{it})$. We drop time $t$ and individual $i$ subscripts for the rest of this subsection and describe the rational household problem recursively.

A household of age $j$, with liquid and illiquid asset holdings $b$ and $a$, persistent earnings $\eta$ and labor-market status $z$ faces the decision problem
\begin{equation}\label{eq:Bellman}
	V(j, b, a, \eta, z) = \max_{c, h, d} \Big[ (1-\beta) u(c, h)^{1-\sigma}
	+ \beta \mathbb E \big[ V(j+1, b', a', \eta', z')^{1-\gamma} \mid j, \eta, z \big]^{\frac{1-\sigma}{1-\gamma}} \Big]^{\frac{1}{1-\sigma}},
\end{equation}
subject to the environment \eqref{eq:earnings} -- \eqref{eq:borrowing_constraint}. The terminal condition at the end of life is $V(J+1, b', a', \eta', z') = \Phi(b' + a')$, so that the agent at age $J$ chooses between consumption and the bequest without any residual uncertainty. Because of the fixed cost, the household either leaves its illiquid account untouched, $d = 0$, or pays $\kappa$ to rebalance its portfolio.

We denote the rational policy functions that solve the Bellman equation \eqref{eq:Bellman} as $c^{\rm RE}(s)$, $h^{\rm RE}(s)$ and $d^{\rm RE}(s)$. Next-period holdings $b'$ and $a'$ follow from the budget constraints.

\subsection{AI Agents}\label{sec:model_AI}

\begin{figure}[t]
	\centering
	\caption{The rational agent and the AI agent.}
	\label{fig:agents}
	\begin{tikzpicture}[x=1mm, y=1mm, thick,
		txt/.style={inner sep=0pt, align=center},
		arr/.style={-{Stealth[length=2mm]}, black!55}]
		\draw[black!45, rounded corners=2pt] (18.6, -1.7) rectangle (35.5, -30.4);
		\draw[REblue, fill=REblue!4, rounded corners=2pt] (44.3, -1.25) rectangle (86.5, -12.35);
		\draw[AIorange, fill=AIorange!6, rounded corners=2pt] (44.3, -19.75) rectangle (86.5, -30.85);
		\draw[black!45, rounded corners=2pt] (96, -2.6) rectangle (112.9, -11);
		\draw[black!45, rounded corners=2pt] (96, -21.1) rectangle (112.9, -29.5);
		\draw[black!80, rounded corners=2pt] (122.4, -1.7) rectangle (154, -30.4);
		\node[REblue, font=\small\bfseries, anchor=west] at (0, -6.8) {Rational};
		\node[AIorange, font=\small\bfseries, anchor=west] at (0, -25.3) {AI agent};
		\node[txt, font=\small, text width=16mm] at (27.05, -16.05) {state $s$ \\[0.6mm] {\footnotesize $(j, b, a, \eta, z)$}};
		\node[txt, text width=40mm] at (65.4, -6.8) {{\small\bfseries\color{REblue}Bellman equation} \\[-0.4mm] {\footnotesize preferences $\beta$, $\gamma$, $\sigma$, $\Phi$}};
		\node[txt, text width=40mm] at (65.4, -25.3) {{\small\bfseries\color{AIorange}LLM answers a prompt} \\[-0.4mm] {\footnotesize that states $\mathcal E$ and $s$}};
		\node[txt, font=\small] at (104.45, -6.8) {$c, h, d$};
		\node[txt, font=\small] at (104.45, -25.3) {$c, h, d$};
		\node[txt, anchor=west, align=left, text width=28mm] at (124.6, -16.05)
			{{\small\bfseries Environment $\mathcal E$} \\[0.8mm] {\footnotesize shocks, returns, fixed cost, limits}};
		\foreach \y in {-6.8, -25.3} {
			\draw[arr] (35.5, \y) -- (44.1, \y);
			\draw[arr] (86.5, \y) -- (95.8, \y);
			\draw[arr] (112.9, \y) -- (122.2, \y);
		}
		\draw[arr] (138.2, -30.4) -- (138.2, -38.2) -- (27.05, -38.2) -- (27.05, -30.6);
		\node[fill=white, font=\footnotesize, text=black!65, inner sep=1.2mm] at (82, -38.2) {next period: $s'$};
	\end{tikzpicture}
	\floatnotes{The two agents share the state $s$ and the environment $\mathcal E$, with only the decision rule differing.}
\end{figure}
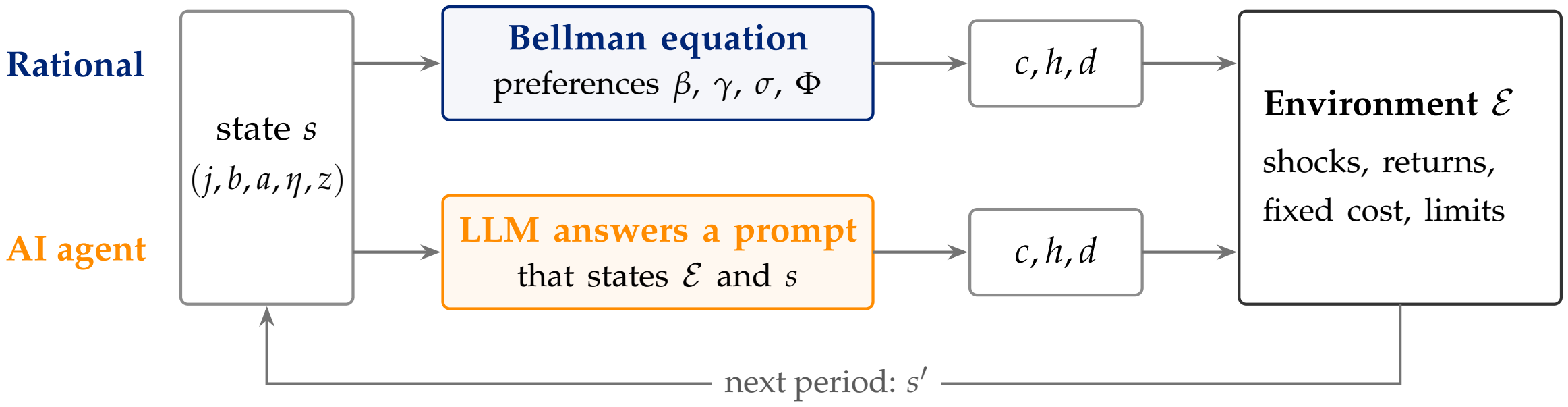

We now introduce our second benchmark. The AI agent operates in the same environment $\mathcal E$ as the rational household. It observes the same state $s = (j, b, a, \eta, z)$ and faces the same budget constraints. It is also given the same description of the exogenous income process. The only object that changes is the decision rule that maps states into consumption choices. Instead of solving the Bellman equation \eqref{eq:Bellman}, the decision rule is given by the forward pass of a frozen large language model. Figure~\ref{fig:agents} compares the two agents.

\paragraph{Decision rule.}
We describe the environment $\mathcal E$ and the household's state $s$ to a large language model (LLM) in natural language, and we ask it for the household's choices. Its answer is the decision rule of the AI agent,
\begin{equation}\label{eq:model_ai_rule}
	\big( c^{\rm AI}(s), h^{\rm AI}(s), d^{\rm AI}(s) \big) = \mathrm{LLM} \big( \mathrm{prompt}(s; \mathcal E) \big),
\end{equation}
where $\mathrm{prompt}(s; \mathcal E)$ is the text that states the environment and the state. Next-period holdings $b'$ and $a'$ follow from the budget constraints, as for the rational household. We impose the constraints \eqref{eq:borrowing_constraint} on the answer, so that the AI agent chooses from the same budget set as the rational household. The language model is frozen: we use it as released, without further training and without showing it examples of household choices.\footnote{
	In the language of applied AI, our setup is \textit{zero-shot}.
}
There is no value function and no Euler equation behind \eqref{eq:model_ai_rule}. The rule is the counterpart of the rational policy functions $c^{\rm RE}(s)$, $h^{\rm RE}(s)$ and $d^{\rm RE}(s)$.

\paragraph{Why a structural approach?}
We describe to the AI agent the whole environment of Section~\ref{sec:model_environment}, and nothing else. An alternative would be to tell the AI agent less and to let it fill in the world of a typical household on its own, for example how long it lives or which other expenses it faces. We state the environment in full for three reasons. First, we want to learn how the decisions of the AI agent depart from those of the rational household. If the AI agent were free to assume that it lives longer than the rational household, we could not tell a difference in decision rules from a difference in environments. Second, a structural approach leaves us with as few degrees of freedom as possible, so our approach is meant to tame and discipline what \citet{Sargent1993} described as the ``wilderness'' of choices that a researcher faces when giving up the discipline of rational expectations. An environment that is written down in equations can be put into words in essentially one way. Which parts of the world to describe and which to leave out, in contrast, can be chosen in many ways. Leaving the environment open would therefore not remove assumptions. It would turn them into degrees of freedom in the design of the prompt, where little disciplines them. Third, to study aggregates we have to simulate AI households one decision at a time. This requires an environment that can be simulated, with budget constraints that add up.

\paragraph{Memory.}

The decision rule \eqref{eq:model_ai_rule} is Markov in the household's current state, just like the rational policy functions in Section~\ref{sec:model_rational}. The AI agent is asked anew in every period and does not remember its past choices. The alternative is to simulate every AI household period by period, with a prompt that also states its history $\mathcal H$ of past states and choices, $\mathrm{LLM}(\mathrm{prompt}(s, \mathcal H; \mathcal E))$. We use the rule without memory for two reasons. First, the two track each other closely: at the same states, an AI agent with memory makes similar choices (see Section~\ref{sec:calibration-computation}). Second, the rule without memory can be computed like a policy function, at a fixed set of states. A simulation with memory requires one query for every household in every period, which makes estimating the AI economy much more compute-intensive.

\paragraph{Types.}
The behavior of the rational household is governed by its preferences. The AI agent is given none: its prompt contains no utility function, no discount factor and no bequest motive. In their place, we consider two types of AI agents, whose prompts differ only in their opening. The regular type is instructed to decide like a typical household, and the impatient type like an impatient one. The share $\pi$ of the impatient type is the one parameter of the AI agent's decision rule. We estimate it in Section~\ref{sec:calibration-estimation}, where it plays a role similar to the discount factor $\beta$ in the rational economy. We also use several pre-trained language models, with equal shares that we fix in advance, so that our results do not depend on the properties of any one of them. A decision rule is therefore a pair: a language model, and a type, which sets the opening of the prompt. The AI economy is a population of such decision rules: each household follows one language model and one type throughout its life.

\paragraph{Beliefs, plans, and reasons.}
The decision rule of the rational household can be decomposed into beliefs, preferences and optimization. That of the AI agent cannot, because \eqref{eq:model_ai_rule} returns only the choice. Because the decision rule operates in natural language, however, we can query the AI agent at any state $s$ for objects beyond the choices.  We can ask the agent what it expects, for example its chance of finding a job, what it plans to spend, and why it chose as it did. Section~\ref{sec:results} uses these natural-language elicitations to study why the AI agent departs from the rational household.

\section{Taking the Model to Data}\label{sec:calibration}

The model is calibrated at a monthly frequency to the United States.\footnote{
	The model of \cite{KaplanViolante2014}, henceforth KV, is quarterly. We move to a monthly frequency because unemployment insurance is paid monthly. Appendix~B lists every departure from KV.
}
The rational household and the AI agent face the same environment $\mathcal E$. This is the environment in which we solve the rational household's dynamic program, and it is also the environment we describe in natural language to the AI agent (see Appendix~A for the prompts). Preferences and the bequest motive enter only the rational expectations solution. The AI agent is never given a utility function. Unless stated otherwise, we follow the calibration of KV, and all dollar amounts are in 2001 dollars.\footnote{
	As in KV, the mean annual earnings of employed households over working life are $\$53{,}000$ in 2001 dollars. 	The prompt of the AI agent states all amounts in 2024 dollars. We convert model amounts using the factor $83{,}730/53{,}000$, the ratio of mean household income in 2024 to the mean annual earnings of employed households in KV. We convert data using the CPI.
}
We take the model to the data in two stages. In the first stage, we set parameters outside the model. These are parameters that we can either measure directly in the data or take from KV. With the exception of the rational household's preference parameters, they describe the environment and are the same in both economies. Section~\ref{sec:calibration-external} discusses demographics, preferences, assets, retirement income and taxes, Section~\ref{sec:calibration-ui} unemployment and unemployment insurance, and Section~\ref{sec:calibration-earnings} earnings. In the second stage, we estimate the remaining parameters inside the model, separately for each economy (Section~\ref{sec:calibration-estimation}). Section~\ref{sec:calibration-computation} describes how we solve the two economies.

\subsection{Parameters Set Outside the Model}\label{sec:calibration-external}

Table~\ref{tab:cal_params} reports all parameters that we set outside the model, together with their sources.

\paragraph{Demographics.}
Households enter working life at age $22$, retire at age $60$, and die deterministically at age $80$. This implies $J^w = 38 \times 12$ working periods and $J^r = 20 \times 12$ retirement periods.

\paragraph{Preferences.}
Following KV, we assume per-period utility takes the Cobb-Douglas form $u(c, h) = c^\omega h^{1-\omega}$ and set the expenditure share of nondurable consumption to $\omega = 0.85$. We also adopt their values for risk aversion, $\gamma = 4$, and the elasticity of intertemporal substitution, $1/\sigma = 1.5$. Following \cite{DeNardi2004}, we parameterize the bequest motive as
\begin{equation*}
	\Phi(b + a) = \phi (b + a + \bar a),
\end{equation*}
where $\phi$ governs the strength of the bequest motive and $\bar a$ captures the wealth threshold above which bequests behave as a luxury good. We estimate the discount factor $\beta$ and the bequest parameters $\phi$ and $\bar a$ in Section~\ref{sec:calibration-estimation}.

\paragraph{Assets.}
We take asset returns from KV. Net of taxes on asset income, the annual real return is $-1.41\%$ on liquid savings and $2.21\%$ on the illiquid asset. The prices $q^b$ and $q^a$ in Section~\ref{sec:model_environment} are the inverses of the corresponding gross monthly returns. We denote by $r^b$ the annual real interest rate on liquid debt, which determines the price $q^b(b')$ when $b' < 0$. We estimate $r^b$ and the fixed cost $\kappa$ in Section~\ref{sec:calibration-estimation}. Illiquid holdings provide housing services at a monthly rate of $\zeta = 0.01/3$, which corresponds to the quarterly rate of $0.01$ in KV.\footnote{
	As in their code and Online Supplement (Appendix E), housing services depend on the illiquid holdings $a_{i,t+1}$ that the household chooses for the next period. Their main text uses the holdings $a_{it}$ at the beginning of the period.
}

\paragraph{Automatic retirement contribution.}
Employed households contribute $5\%$ of their after-tax earnings to the illiquid account: we set $\psi(z_{it}) = 0.05$ when the household is employed and $\psi(z_{it}) = 0$ otherwise. The automatic contribution captures retirement saving that is deducted from pay and that requires no active decision by the household. In the 2001 SCF, employee contributions to 401(k)-type plans amount to $4.6\%$ of after-tax pay among households with wage income and a head between ages $22$ and $59$.\footnote{
	We measure employee contributions on the current jobs of head and spouse. Among these households, $46\%$ contribute, and participation rises steeply with pay, so a common contribution share is a simplification. Employer contributions amount to a further $3.4\%$ of after-tax pay. We do not include them because they are compensation in addition to wages, on which our earnings process is estimated. Contributions to IRAs correspond to chosen deposits $d$ in the model, and defined-benefit plans are not part of $a$. Finally, contributions are deducted before taxes in the data, while the model's contribution is a share of after-tax income.
}

\paragraph{Borrowing limit.}
During working life, households can borrow up to $2.22$ months of potential earnings. This is the borrowing limit in KV, who set it to $74\%$ of quarterly earnings.\footnote{
	The limit is set at the start of each quarter.
}
Potential earnings $\exp(\chi(j) + \eta)$ are what a household would earn if it were employed, so losing a job does not lower its borrowing limit. The limit is tightened where necessary so that a household can always repay its debt by retirement, even at the lowest possible income in every remaining period. In our model, this is income after the exhaustion of unemployment benefits. Households enter retirement without debt and cannot borrow in retirement.

\paragraph{Retirement income.}
As in KV, a household's persistent earnings component at retirement is a proxy for its average lifetime earnings. The pension applies the Social Security benefit formula to this proxy. The formula has replacement rates of $0.90$, $0.32$ and $0.15$ between its bend points. It is applied separately to the two members of the household, who account for shares $0.84$ and $0.16$ of household earnings. Pensions are scaled so that the mean pension is $\$28{,}000$ per year.

\paragraph{Taxes.}
Household income is taxed according to the progressive income tax schedule in KV, which is a piecewise cubic function of income. Earnings are also subject to a payroll tax of $12.4\%$ up to an earnings cap. The payroll tax is levied separately on the earnings of the two members of the household. Consumption is taxed at rate $\tau^c = 7.2\%$.

\begin{table}[t]
	\centering
	\caption{Parameters set outside the model.}
	\label{tab:cal_params}
	\small
	\begin{tabular}{l c l}
	\toprule
	Parameter & Value & Source \\
	\midrule
	\multicolumn{3}{l}{\emph{Demographics (monthly)}} \\
	Working life $J^w$, retirement $J^r$ & $456$, $240$ & Ages 22-60, 60-80 \\
	\addlinespace
	\multicolumn{3}{l}{\emph{Preferences}} \\
	Risk aversion $\gamma$, IES $1/\sigma$ & $4$, $1.5$ & KV \\
	Nondurable share $\omega$ & $0.85$ & KV \\
	\addlinespace
	\multicolumn{3}{l}{\emph{Assets}} \\
	Return on liquid savings, annual & $-1.41\%$ & KV \\
	Return on the illiquid asset, annual & $2.21\%$ & KV \\
	Housing services $\zeta$ & $0.01/3$ & KV \\
	Automatic contribution $\psi(z)$, employed & $0.05$ & SCF 2001 \\
	Credit line, months of potential earnings & $2.22$ & KV \\
	\addlinespace
	\multicolumn{3}{l}{\emph{Earnings}} \\
	Age profile $\chi(j)$ & cubic & KV, re-estimated \\
	Initial variance $\sigma_0^2$ & $0.174$ & KV's PSID moments \\
	Quarterly innovation variance $\sigma_\nu^2$ & $0.0030$ & KV's PSID moments \\
	\addlinespace
	\multicolumn{3}{l}{\emph{Unemployment and UI}} \\
	Job loss, average monthly hazard & $0.60\%$ & BLS U-2; DOL \\
	Job loss, elasticity to $\exp(\eta)$ & $-0.5$ & \cite{Mueller2017}; SIPP \\
	Job finding $f_1, \ldots, f_6$; $f^x$ & see text & \cite{GanongNoel2019} \\
	After-tax income on UI, after exhaustion & $0.83$, $0.54$ & \cite{GanongNoel2019} \\
	UI cap, monthly (2024 dollars) & $\$2{,}440$ & DOL \\
	\addlinespace
	\multicolumn{3}{l}{\emph{Taxes and pensions}} \\
	Income tax; payroll tax & KV's schedule; $12.4\%$ & KV \\
	Consumption tax $\tau^c$ & $7.2\%$ & KV \\
	Mean pension, annual & $\$28{,}000$ & KV \\
	\bottomrule
	\end{tabular}
\end{table}

\subsection{Unemployment and Unemployment Insurance}\label{sec:calibration-ui}

Unemployment risk and unemployment insurance (UI) are our main addition to the environment of KV. Our calibration builds on \cite{GanongNoel2019}.

\paragraph{Labor-market status.}
The labor-market status $z_{it}$ takes values in $\{z^e, z^u_1, \ldots, z^u_6, z^x, z^r\}$, where $z^e$ denotes employment, $z^u_k$ denotes the $k$-th month of an unemployment spell receiving UI, $z^x$ denotes unemployment after exhaustion of UI benefits, and $z^r$ denotes retirement. The maximum UI duration is six months, the $26$ weeks of benefits in the baseline sample of \cite{GanongNoel2019}.

\paragraph{Income while unemployed.}
We normalize $z^e = 0$, so that employed earnings equal $\exp(\chi(j_{it}) + \eta_{it})$. \cite{GanongNoel2019} report a median net replacement rate near $0.83$ during UI and a corresponding ratio of $0.54$ after exhaustion, which captures spousal earnings, SNAP, and other transfer income. Both are measured after taxes. We therefore calibrate $z^u_k$ and $z^x$ so that an unemployed household's after-tax income is $0.83$ of its after-tax employed earnings during UI and $0.54$ after exhaustion.\footnote{
	Because the tax schedule is progressive, the values of $z^u_k$ and $z^x$ that deliver these ratios vary with age and persistent earnings, and we solve for them at each state. The income of an unemployed household is exempt from the payroll tax.
}

UI benefits are capped. In the model, the UI benefit is the difference between a household's income during UI and its income after exhaustion. We cap this benefit at $\$2{,}440$ per month in 2024 dollars, the average of state maximum weekly benefits in 2024, weighted by continued claims.\footnote{
	Maximum weekly benefits without dependents' allowances are from the Department of Labor's \textit{Significant Provisions of State UI Laws} (July 2024). We weight states by continued weeks claimed in 2024 (ETA 539). The unweighted median is $\$561$ per week. Since households that enter unemployment tend to have low earnings, the median replacement rate among UI entrants remains $0.83$.
}
The cap binds for about a fifth of employed households, most of them high earners, whose replacement rate during UI is therefore below $0.83$.

\paragraph{Job loss.}
The job-separation hazard from $z^e$ to $z^u_1$ declines with persistent earnings according to
\begin{equation*}
	\delta(\eta) = \bar \delta \exp(-0.5 \eta).
\end{equation*}
We set the elasticity to $-0.5$ to match the ratio of separation rates below and above the median wage in \cite{Mueller2017}. In the SIPP (2013-2016), the slope of the monthly job-loss rate on log earnings relative to the age median is $-0.51$. The separation hazard does not depend on age.\footnote{
	In the CPS (2014-2016), the separation rate of job losers falls with age only until about age $35$. In the SIPP, its decline with age conditional on earnings is small.
}
We choose $\bar \delta$ to target two moments. Between 1990 and 2019, the unemployment rate of job losers averaged $3.05\%$ and the insured unemployment rate averaged $2.31\%$.\footnote{
	The unemployment rate of job losers is the BLS U-2 rate, which includes persons who completed temporary jobs. The insured unemployment rate is from the Department of Labor. The overall unemployment rate averaged $5.8\%$ over the same period. The remainder consists of new entrants, reentrants and job leavers, who are outside our model.
}
The model comes close to both, with $2.99\%$ and $2.20\%$. The resulting average separation hazard is $0.60\%$ per month, or $7\%$ per year.

\paragraph{Job finding.}
The job-finding hazard from each unemployed state $z^u_k$ back to $z^e$ varies with spell duration $k$.\footnote{
	Following \cite{GanongNoel2019}, we set $(f_1, \ldots, f_6) = (0.193, 0.230, 0.212, 0.183, 0.188, 0.259)$, which are their estimated hazards in the six months of UI. The post-exhaustion finding hazard out of $z^x$ is $f^x = 0.163$. This is the mean of their estimated hazards in months $7$ to $11$, and it is in line with the long-term-unemployed monthly rates reported in \cite{KruegerMueller2016}.
}
Job finding rises in the sixth month of a spell, when UI benefits are about to run out. Conditional on not finding a job, the UI clock advances mechanically from $z^u_k$ to $z^u_{k+1}$ for $k < 6$. After $z^u_6$, the agent transitions to $z^x$ if no employment is found. At age $J^w + 1$, the agent transitions deterministically to state $z^r$ and remains there until age $J$. In the model, an unemployment spell lasts $5.1$ months on average, of which $3.6$ months are spent receiving UI.

\begin{figure}[t]
	\centering
	\caption{Finding a job.}
	\label{fig:finding}
	\includegraphics{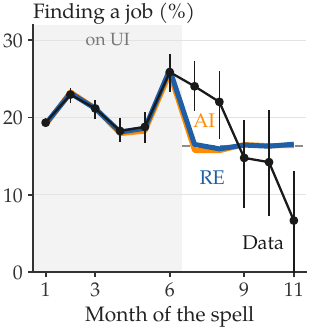}\hfill
	\includegraphics{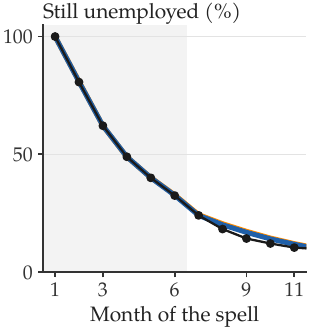}\hfill
	\includegraphics{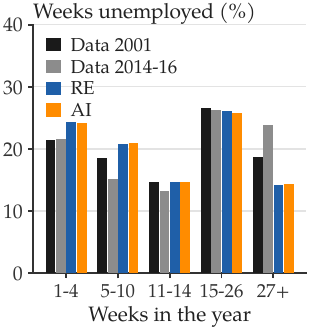}
	\floatnotes{\cite{GanongNoel2019}; BLS, Work Experience of the Population.}
\end{figure}

Figure~\ref{fig:finding} and Table~\ref{tab:ui} compare the resulting labor-market process with the data. The model matches job finding during UI, including the spike at exhaustion. After exhaustion, the job-finding hazard is constant in the model. Table~\ref{tab:ui} also reports four moments that we do not target. The model comes close to the share of the population that is unemployed at some point during the year. It understates the share of UI recipients who exhaust their benefits, $24\%$ compared to $38\%$ in the data. It overstates the share of unemployed job losers who receive UI, because every job loser in the model is eligible and claims. Finally, the model misses the persistent earnings losses of displaced workers \citep{DavisVonWachter2011,Stevens1997,LachowskaMasWoodbury2020}: a household that finds a new job returns to the earnings it had before the job loss. Since the labor-market process is exogenous, it is the same in both economies, and the two columns in Table~\ref{tab:ui} differ only because of simulation noise.

\subsection{Earnings}\label{sec:calibration-earnings}

As in KV, the age profile $\chi(j)$ is a cubic polynomial in age, which we evaluate at monthly ages, and the persistent component $\eta_{it}$ follows a random walk. At age $1$, it is drawn from $\mathcal N(0, \sigma_0^2)$. An innovation drawn from $\mathcal N(0, \sigma_\nu^2)$ then arrives at the end of every quarter in which the household is employed. It stays constant during retirement and during an unemployment spell, because UI benefits depend on earnings before job loss. There is no separate transitory earnings shock.\footnote{
	This follows the code of KV. We also use their discretization of $\eta_{it}$ with $21$ states at each age.
}

KV estimate the age profile and the two variances using PSID data on household labor income, which includes UI benefits. Their earnings process therefore already contains the income fluctuations caused by unemployment, which our model generates explicitly. We therefore re-estimate the age profile and the two variances so that our model with unemployment matches the same moments as KV: mean log annual household labor income by age, the variance of its residual at age $22$, and the increase in this variance up to age $59$, from $0.18$ to about $0.64$. These moments do not depend on household choices, so we can estimate them from the exogenous earnings process alone. We obtain $\sigma_0^2 = 0.174$ and $\sigma_\nu^2 = 0.0030$, close to the values of $0.18$ and $0.003$ in KV. We normalize the intercept of $\chi(j)$ so that the mean annual earnings of employed households over working life are $\$53{,}000$, as in KV.

\begin{figure}[t]
	\centering
	\caption{Earnings.}
	\label{fig:earnings}
	\includegraphics{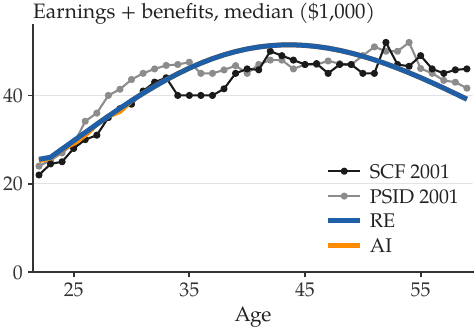}\hfill
	\includegraphics{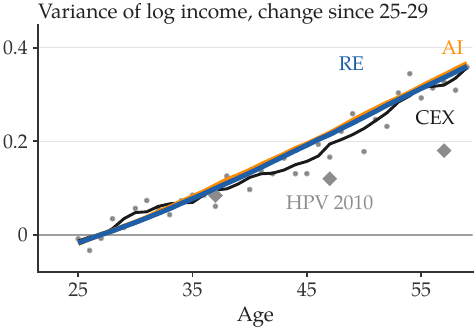}
	\floatnotes{SCF 2001; PSID 2001; CEX 1996-2012; \cite{HeathcotePerriViolante2010}. Earnings plus benefits are in 2001 dollars.}
\end{figure}

Figure~\ref{fig:earnings} compares earnings in the model with the data. The model captures the hump shape of median earnings over the life cycle and the increase in the variance of log income with age. After age $50$, median earnings fall faster in the model than in the data.

\subsection{Estimation}\label{sec:calibration-estimation}

We now estimate the remaining parameters. For the parameters that can be measured directly in the data, we set them outside the model in Sections~\ref{sec:calibration-external} to \ref{sec:calibration-earnings}. Other parameters cannot be directly observed in empirical data, for example the household's discount factor or the strength of the bequest motive. The same is true for two additional parameters of the environment. The fixed cost $\kappa$ stands in for all the reasons, psychological ones included, for which households rarely move money between their accounts, so it is not directly measurable. Similarly, the borrowing rate $r^b$ stands in for the cost of all unsecured borrowing. For these parameters, we follow a structural estimation approach \citep{GourinchasParker2002}, choosing them so that the model reproduces moments of the data that are informative about them.

Importantly, these structural parameter estimates depends on the data and on the decision rule jointly: e.g., the data identify the fixed cost at which a given decision rule reproduces the balance sheets we observe. The fixed cost estimated under rational expectations is therefore conditional on rational behavior. For this reason, we estimate the rational and the AI economy separately. An alternative would be to run the AI economy at the parameters of the rational economy, on the grounds that only the decision rule should differ between the two. This would not hold the environment fixed. It would impose on AI households a fixed cost that is inferred under the assumption that households are rational. Estimating each model again is common practice when two models are compared. A representative-agent model, for example, is not compared to a heterogeneous-agent model at the same discount factor. It is calibrated again, so that both models match the same interest rate.

What we hold fixed across the two economies is the structure of the environment, the parameters that we measure outside the model, the targets and the estimator. Two of the estimated parameters are part of the environment, the fixed cost and the borrowing rate, and we estimate them in both economies. The other estimated parameters are part of the decision rule. For the rational household, these are the discount factor and the bequest parameters. For the AI agent, we do not estimate preference parameters: instead, we estimate the share $\pi$ of impatient agents (Section~\ref{sec:model_AI}). We then compare the two economies, each at its own estimates. Since both are disciplined by the same moments and the same estimator, the untargeted moments of Section~\ref{sec:untargeted} and the consumption puzzles of Section~\ref{sec:results} test the two decision rules out of sample.

\paragraph{Targets.}
We estimate both economies using the same five moments.\footnote{
	We compute each moment in the model in the same way as in the data. In particular, we measure balances in the model on a random day of the month, since the SCF records them on the day of the interview. Appendix~D.1 describes how we construct each target.
}
The first three are the moments targeted by KV. We measure them in the 2001 SCF using the sample of KV, which excludes the top $5\%$ of households by net worth. The first is the median illiquid wealth of households between ages $22$ and $79$, $\$54{,}600$. The second is the share of borrowers: among households with positive labor income and a head between ages $22$ and $59$, $17.8\%$ have negative net liquid wealth.\footnote{
	KV target a borrower share of $26\%$. This is the midpoint of a range from $17\%$, the share of households with negative net liquid wealth, to $37\%$, the share with any credit card debt. We target the lower end, which KV describe as the ``exact counterpart of borrowers in the model''.
}
The third is the share of hand-to-mouth households, one third in KV. The last two discipline the bequest motive: the median net worth of households between ages $70$ and $79$, $\$140{,}400$ in the same SCF sample, and the share of decedents who leave no bequest, $20\%$ in \cite{HurdSmith2001}.

\paragraph{Estimator.}
Let $\hat m$ denote the vector of the five target moments and $m(\theta)$ its model counterpart at parameters $\theta$. We estimate
\begin{equation}\label{eq:smm}
	\hat \theta = \arg\min_\theta \big( \hat m - m(\theta) \big)' W \big( \hat m - m(\theta) \big),
\end{equation}
where $W$ is a weighting matrix. In the rational economy, we estimate $\theta = (\beta, r^b, \kappa, \phi, \bar a)$. With five parameters and five moments, the rational economy is exactly identified, so that $m(\hat \theta) = \hat m$ for any $W$. In the AI economy, we estimate $\theta = (\kappa, r^b, \pi)$. With only three parameters, the AI economy cannot match all five moments, which works against the AI agent. In particular, the AI agent has no parameter that governs bequests. We therefore choose $W$ to place equal weight on the squared proportional deviations in median illiquid wealth, the share of borrowers and the hand-to-mouth share, and no weight on the two bequest moments.

The share of impatient agents $\pi$ is the one parameter of the AI agent's decision rule that we estimate. We introduce it because the AI economy needs it. In the rational economy, the discount factor governs how much wealth households hold and how many of them borrow. An AI economy without a parameter in this role is left with the fixed cost and the borrowing rate, and with these two alone we could not bring it close to the targets. We view this as a lesson for the approach more generally. The decision rule of the AI agent needs a parameter along the dimension of behavior on which the targeted moments depend most. In our application, this is patience. In an application to asset prices, it would likely be the attitude towards risk.

\paragraph{Estimates.}
Table~\ref{tab:estimation} reports the estimated parameters and the model fit. In the rational economy, we estimate an annual discount factor of $\beta = 0.930$, a real borrowing rate of $r^b = 7.74\%$, and a fixed cost of $\kappa = \$132$. The estimated bequest parameters are $\phi = 0.0181$ and $\bar a = \$614{,}000$. The rational economy matches all five targets. Although we estimate all parameters jointly, each moment is particularly informative about one of them. Median illiquid wealth is informative about $\beta$, the share of borrowers about $r^b$, and the hand-to-mouth share about $\kappa$. Net worth late in life is informative about $\phi$. And the share of households that leave no bequest is informative about $\bar a$, which governs whether households with little wealth leave a bequest.

In the AI economy, we estimate $\kappa = \$171$, $r^b = 5.50\%$ and $\pi = 0.27$, so about a quarter of AI households are of the impatient type. The impatient share is most informative about the share of borrowers, since impatient households are the ones most likely to borrow. The AI economy matches the hand-to-mouth share with $34.8\%$. It understates the share of borrowers, $13.4\%$ compared to $17.8\%$ in the data. It also understates illiquid wealth, whose median is $\$37{,}700$, about two thirds of its value in the data. AI households also hold too little wealth late in life: their median net worth between ages $70$ and $79$ is $\$53{,}200$, compared to $\$140{,}400$ in the data. At the same time, only $15.3\%$ of AI households leave no bequest, compared to $20\%$ in the data. With three parameters for five moments, a somewhat worse fit than in the rational economy is expected. We return to wealth over the life cycle in Section~\ref{sec:untargeted-wealth}.

\begin{table}[t]
	\centering
	\caption{Estimation: targets and parameters.}
	\label{tab:estimation}
	\small
	\begin{tabular}{l r r r}
	\toprule
	 & Data & RE & AI \\
	\midrule
	\multicolumn{4}{l}{\emph{Targets}} \\
	Median illiquid wealth (\$) & $54{,}600$ & $54{,}600$ & $37{,}700$ \\
	Borrowers, random day (\%) & $17.8$ & $17.8$ & $13.4$ \\
	Hand-to-mouth (\%) & $33.3$ & $33.3$ & $34.8$ \\
	Median net worth, ages 70-79 (\$) & $140{,}400$ & $140{,}400$ & $53{,}200$ \\
	Decedents leaving nothing (\%) & $20.0$ & $19.9$ & $15.3$ \\
	\addlinespace
	\multicolumn{4}{l}{\emph{Parameters}} \\
	Discount factor $\beta$, annual & & $0.930$ & \\
	Borrowing rate $r^b$, real (\%) & & $7.74$ & $5.50$ \\
	Fixed cost $\kappa$ (\$) & & $132$ & $171$ \\
	Bequest weight $\phi$ & & $0.0181$ & \\
	Bequest shifter $\bar a$ (\$) & & $614{,}000$ & \\
	Impatient share $\pi$ & & & $0.27$ \\
	\bottomrule
	\end{tabular}
	\floatnotes{SCF 2001, KV's sample; \cite{KaplanViolante2014}; \cite{HurdSmith2001}. 2001 dollars. The hand-to-mouth share is measured as in KV for RE and by the survey rule on a random day for AI (Appendix~D.1). The bequest moments are not targeted in the AI economy.}
\end{table}

\subsection{Computation}\label{sec:calibration-computation}

This section describes how we solve the rational and the AI economy.

\paragraph{Rational expectations.}
The model of KV is fairly difficult to solve. The fixed cost makes the household's problem non-convex, so that first-order conditions do not characterize the solution, and with two assets the state space is large. Our model adds a state variable, the labor-market status, and is calibrated at a monthly frequency. We solve this class of models globally on graphics processing units (GPUs), using an algorithm that scales to more than $100$ billion grid points on NVIDIA H100 GPUs. In the estimation, we solve our model on $3.5$ billion grid points in less than two minutes.

\paragraph{AI agents.}
The AI agent is a mixture of four large language models (LLMs) with equal weights: Claude Opus 5.5 (Anthropic), Gemini 4 Argon (Google), and GPT-5.6 Terra and GPT-5.6 Luna (OpenAI). We query every LLM at medium reasoning effort and leave its other sampling settings at the provider's defaults. Each LLM answers as two types, whose prompts differ only in their opening (Appendix~A.1). The regular type is instructed to simulate the consumption-savings decisions of a typical US household, and the impatient type those of a household in the top quartile of impatience. The share $\pi$ of the impatient type is the parameter that we estimate in Section~\ref{sec:calibration-estimation}, where it plays the role of the discount factor $\beta$ in the rational economy. %

The AI economy poses a different challenge. There is no dynamic program to solve, but every decision of an AI agent requires one query to each LLM, with a prompt of about $3{,}300$ to $3{,}900$ tokens, depending on the tokenizer. We simulate the life-cycle paths of $16{,}000$ households, each of which lives for $696$ months. Querying the LLMs month by month along each of these paths, which we refer to as an online simulation, would take about $11$ million queries for every LLM and type. We therefore solve the AI economy on a grid, much like the rational economy. We ask each LLM and type for its decision at the same $339$ discretized states and interpolate between them to obtain the AI agent's policy functions.\footnote{Figure~\ref{fig:policy} plots the resulting consumption policy function of an employed household next to that of the rational household.} The $16{,}000$ simulated households then follow these policy functions. On the grid, the AI agent decides without knowing the history of the household. In an online simulation, its prompt includes its own history. We run a set of online simulations to check that the two approaches agree. Figure~\ref{fig:grid-online} compares them at identical states near age $40$. The correlation between consumption decisions on the grid and online is high, ranging from $0.79$ to $0.94$ across LLMs.

\setcounter{topnumber}{2}
\setcounter{totalnumber}{2}
\section{Untargeted Moments}\label{sec:untargeted}

The estimation of Section~\ref{sec:calibration-estimation} disciplines both economies with the same five moments of household balance sheets. We now compare the two estimated economies with data that we did not use in the estimation: wealth, consumption and saving over the life cycle, wealth in retirement, and the response of consumption to income shocks. Rational expectations models have been developed over decades to match these facts.

We organize the results of this section into three main findings. First, where the rational economy fits the data, the AI economy fits about as well. This holds for consumption over working life, for saving rates across the income distribution, and for mean net worth. Second, the AI economy is closer to the data on two facts that the rational economy misses: who is hand-to-mouth (Figure~\ref{fig:liquid}), and how much wealth differs at retirement among households with the same lifetime earnings (Figure~\ref{fig:retirement}). Third, the AI economy is further from the data on consumption insurance. AI households pass more of a permanent change in income into consumption than rational households, who already pass through more than households in the data (Figure~\ref{fig:passthrough}), and most of them run down their wealth in retirement too fast.

\subsection{Wealth}\label{sec:untargeted-wealth}

\begin{figure}[t]
	\centering
	\caption{Liquid wealth and hand-to-mouth households.}
	\label{fig:liquid}
	\includegraphics{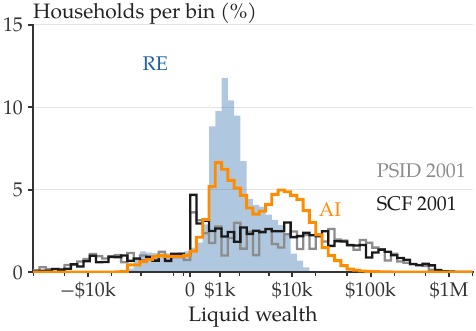}\hfill
	\includegraphics{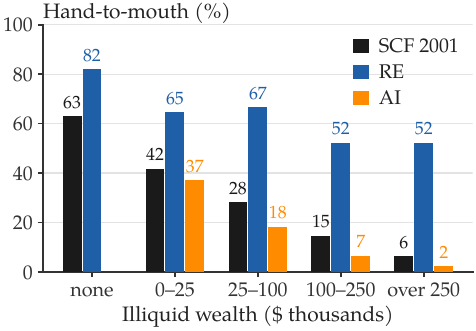}
	\floatnotes{Left: share of households in each bin of liquid wealth, on a scale that is logarithmic away from zero. Right: share of households that are hand-to-mouth by the survey rule of \cite{KaplanViolanteWeidner2014} at monthly pay, by illiquid wealth. SCF 2001, KV's sample, and PSID 2001; heads aged $22$ to $79$; 2001 dollars. A group with fewer than $5\%$ of an economy's households is not drawn.}
\end{figure}

Table~\ref{tab:wealth} compares wealth in the two economies with the 2001 SCF and the 2001 PSID. Only median illiquid wealth is a targeted moment. Households in both economies hold about the right net worth on average, but too little of it is liquid. Mean liquid wealth is $\$2{,}200$ in the rational economy and $\$6{,}200$ in the AI economy, against $\$31{,}000$ in the SCF. This is a familiar shortfall of KV's model. The liquid asset pays a lower return than the illiquid asset, so households hold liquid wealth only as a buffer between costly transfers to the illiquid account. AI households hold a larger buffer than rational households. Their median liquid wealth is $\$2{,}800$, close to the $\$2{,}700$ in the SCF and twice that of rational households. Neither economy has the upper tail of liquid wealth in the data (left panel of Figure~\ref{fig:liquid}), and borrowers owe less in both than in the data. Net worth is more concentrated at the top in both economies than in the SCF, and more so in the AI economy.\footnote{
	Part of this gap comes from the sample, as KV's SCF sample drops the top $5\%$ of net worth and the model is not trimmed.
}

\begin{table}[t]
	\centering
	\caption{Wealth in the data and in the two estimated economies.}
	\label{tab:wealth}
	\small
	\begin{tabular}{l r r r r}
	\toprule
	 & SCF & PSID & RE & AI \\
	\midrule
	\multicolumn{5}{l}{\emph{Median (\$)}} \\
	Net worth & $62{,}236$ & $45{,}000$ & $56{,}588$ & $41{,}792$ \\
	Liquid wealth & $2{,}726$ & $1{,}900$ & $1{,}427$ & $2{,}768$ \\
	Illiquid wealth (target) & $54{,}600$ & $38{,}000$ & $54{,}600$ & $37{,}718$ \\
	\addlinespace
	\multicolumn{5}{l}{\emph{Mean (\$)}} \\
	Net worth & $150{,}369$ & $114{,}244$ & $146{,}774$ & $138{,}532$ \\
	Liquid wealth & $30{,}960$ & $25{,}687$ & $2{,}203$ & $6{,}159$ \\
	Illiquid wealth & $119{,}409$ & $88{,}557$ & $144{,}571$ & $132{,}373$ \\
	Liquid wealth relative to annual earnings & $0.65$ & $0.51$ & $0.05$ & $0.13$ \\
	\addlinespace
	\multicolumn{5}{l}{\emph{Concentration}} \\
	Gini coefficient, liquid wealth & $0.88$ & $0.93$ & $0.59$ & $0.64$ \\
	Gini coefficient, illiquid wealth & $0.65$ & $0.67$ & $0.67$ & $0.72$ \\
	Top $10\%$ share of net worth (\%) & $45.9$ & $45.4$ & $50.1$ & $56.8$ \\
	\bottomrule
	\end{tabular}
	\floatnotes{SCF 2001, KV's sample, which drops the top $5\%$ of net worth, and PSID 2001; households with a head aged $22$ to $79$; 2001 dollars. Model households are not trimmed and have the SCF's age distribution; their liquid wealth is the average balance over the month. Liquid wealth relative to annual earnings is a ratio of means. Median illiquid wealth is an estimation target (Table~\ref{tab:estimation}).}
\end{table}

\paragraph{Hand-to-mouth households.}
Both economies are estimated to a hand-to-mouth share of one third. Who the hand-to-mouth are is not targeted. In the model of KV, the economy spends a large share of a transfer because many households with illiquid wealth are hand-to-mouth. \cite{KaplanViolanteWeidner2014} show that such wealthy hand-to-mouth households are common in the data. The right panel of Figure~\ref{fig:liquid} shows, however, that they become rare as illiquid wealth rises. In the SCF, the hand-to-mouth share falls from $42\%$ of households with up to $\$25{,}000$ of illiquid wealth to $6\%$ of those with more than $\$250{,}000$.

In the rational economy, the share is high and nearly flat: more than half of the households with the most illiquid wealth are hand-to-mouth. Rational households hold little liquid wealth at every level of illiquid wealth, because the illiquid account pays more, and they live on their paycheck between deposits. The AI economy instead reproduces the gradient in the data. As in the data, AI households with substantial illiquid wealth are rarely hand-to-mouth. This is perhaps the AI economy's clearest improvement in fit among the untargeted moments.\footnote{
	Because of the automatic retirement contribution, nearly all households in both economies hold some illiquid wealth, whereas $19\%$ of households in the SCF hold none. The figure omits groups with fewer than $5\%$ of an economy's households, which is why there is no AI bar for the group without illiquid wealth.
}

\begin{figure}[t]
	\centering
	\caption{Wealth by age.}
	\label{fig:wealth-age}
	\includegraphics{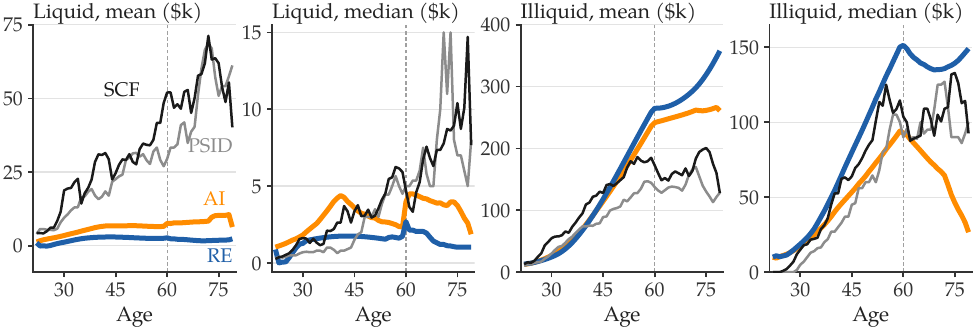}
	\floatnotes{Liquid and illiquid wealth by age of the head, in thousands of 2001 dollars. SCF 2001, KV's sample, and PSID 2001. The dashed line marks retirement.}
\end{figure}

\paragraph{Wealth over the life cycle.}
Figure~\ref{fig:wealth-age} shows liquid and illiquid wealth by age, at the mean and at the median. Liquid wealth falls short of the data at every age, as in Table~\ref{tab:wealth}. The two economies differ in illiquid wealth. Until retirement, the median AI household accumulates illiquid wealth about as fast as households in the data, and the median rational household somewhat faster. After retirement, the rational household keeps its wealth for the bequest. The AI household runs its illiquid wealth down, from a median of $\$89{,}000$ at ages $60$ to $64$ to $\$37{,}000$ at ages $75$ to $79$, while the median in the SCF stays above $\$100{,}000$. This is why AI households have low net worth late in life in Table~\ref{tab:estimation}. The AI agent has no parameter that governs bequests, and our environment has neither uncertain lifespans nor medical expenses, two important reasons why retirees hold on to their wealth \citep{DeNardiFrenchJones2010, DeNardiFrenchJones2016}.

\subsection{Consumption and Saving Over the Life Cycle}\label{sec:untargeted-consumption}

\begin{figure}[t]
	\centering
	\caption{Consumption and saving.}
	\label{fig:consumption}
	\includegraphics{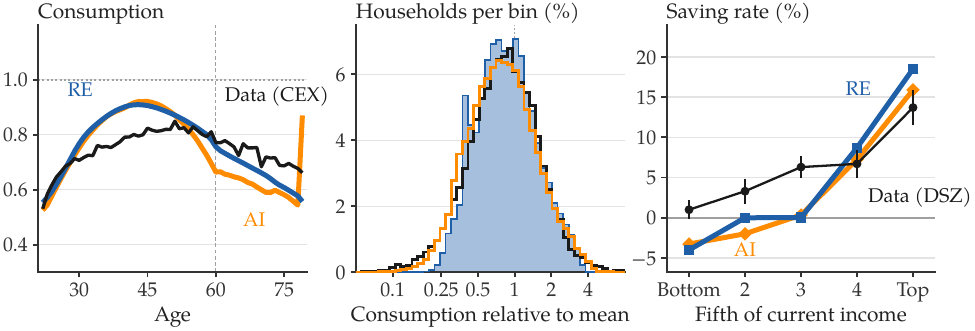}
	\floatnotes{Left: nondurable consumption by age, relative to income after taxes and transfers at ages $40$ to $49$; CEX 1996-2012, with family size, cohort and year effects removed as in \cite{GourinchasParker2002}; the dashed line marks retirement. Middle: share of households in each bin of consumption relative to the mean, on a logarithmic scale; CEX 2001, ages $22$ to $79$. Right: median saving rate of households aged $40$ to $49$ by fifth of current income, where saving is active saving over five years, excluding capital gains, relative to disposable income; \cite{DynanSkinnerZeldes2004}, PSID 1984-1989, with $95\%$ confidence intervals.}
\end{figure}

Figure~\ref{fig:consumption} shows consumption by age, the distribution of consumption across households, and saving rates by income. On all three, the two economies are close to each other over working life.

\paragraph{Consumption by age.}
The left panel shows nondurable consumption by age, as in \cite{GourinchasParker2002}, relative to income at ages $40$ to $49$. Until the early fifties, the consumption profiles of the two economies nearly coincide. Consumption rises with income early in life, peaks in the mid-forties, and then declines. Both humps are more pronounced than in the CEX. Income in the model falls to the pension at age $60$, whereas households in the CEX retire at different ages. The two economies diverge in the late fifties. Earnings decline through the fifties, and the consumption of the AI household follows them down. In retirement, the AI household consumes about a tenth less than the rational household, and both consume less than households in the CEX.

In its last year of life, the AI household raises its consumption by $60\%$. The AI agent is told that life ends at $80$ with certainty and that whatever is left goes to its heirs. The rational household values the bequest through its utility function. The AI agent has no utility function and no parameter that governs the bequest motive, so we expect the AI economy to do worse on this dimension. The jump is absent in the data, where death is not deterministic.

\paragraph{The distribution of consumption.}
The middle panel shows the distribution of consumption across households. Consumption is more dispersed in the AI economy than in the rational economy, and closer to the data. The difference is largest in the left tail. In the CEX and in the AI economy, $12\%$ of households consume less than two fifths of the mean. In the rational economy, $6\%$ do.\footnote{
	The standard deviation of log consumption is $0.64$ in the AI economy, $0.56$ in the rational economy and $0.67$ in the 2001 CEX. The CEX statistic includes measurement error in reported consumption, which the models lack.
}

\paragraph{Saving rates.}
\cite{DynanSkinnerZeldes2004} show that households with higher income save a larger share of it. The right panel compares their median saving rates for households aged $40$ to $49$ with the two economies. Both economies reproduce the gradient and overstate it. The top fifth of income saves more than in the data, and the bottom fifth dissaves, whereas it saves a little in the data. Rational and AI households behave alike: the two lines are within three percentage points of each other in every fifth of income. The same is true when households are ranked by their long-run income (Figure~\ref{fig:saving-longrun}).

\subsection{Wealth in Retirement}\label{sec:untargeted-saving}

\begin{figure}[t]
	\centering
	\caption{Wealth at retirement by lifetime earnings.}
	\label{fig:retirement}
	\includegraphics{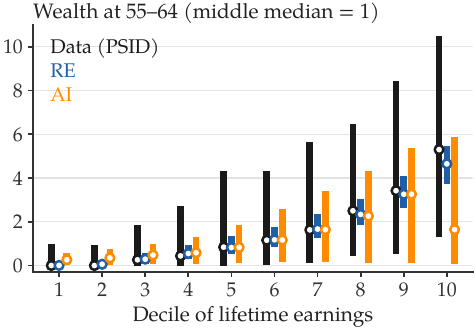}\hfill
	\includegraphics{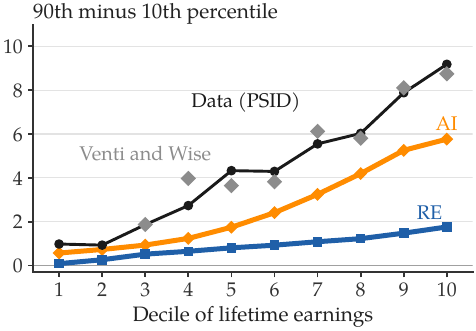}
	\floatnotes{Net worth of households aged $55$ to $64$ by decile of lifetime earnings, as a multiple of the median in the middle deciles: the range from the 10th to the 90th percentile and the median (left), and the width of that range (right). Lifetime earnings are average labor income relative to households of the same age over the waves a household is observed. PSID 1999-2023; \cite{VentiWise2001}, HRS 1992. Model households are observed in the same waves as the PSID's.}
\end{figure}

\paragraph{Wealth at retirement.}
In the data, households with the same lifetime earnings reach retirement with very different wealth. \cite{VentiWise2001} conclude that most of these differences reflect how much households choose to save, and not the shocks that they face. Figure~\ref{fig:retirement} sorts households aged $55$ to $64$ into deciles of lifetime earnings and shows, for each decile, the median and the range from the 10th to the 90th percentile of wealth. In the PSID, this range is wide in every decile. In the rational economy, it is narrow: in the middle deciles, it is about a fifth of the range in the PSID. Rational households share one discount factor and face the same returns, so those with the same earnings save alike, and their wealth differs only through the timing of their shocks. Sorting rational households by decile of lifetime earnings cuts the standard deviation of their wealth by $72\%$. In the PSID, it cuts it by $18\%$.

The AI economy comes much closer to the dispersion in the data. Its range in the middle deciles is half of that in the PSID and more than twice that in the rational economy. Sorting AI households by decile of lifetime earnings cuts the standard deviation of their wealth by $18\%$, as in the PSID. The reason is that AI households differ in how much they save. The AI economy has four language models that each answer as two types (Section~\ref{sec:model_AI}), and households of different models and types save differently, as rational households with different discount factors would \citep{KrusellSmith1998}. The AI economy misses the wealth of households with the highest lifetime earnings: in the top decile, the median is $1.6$ times the median of the middle deciles, against $5.3$ in the PSID.

\begin{figure}[t]
	\centering
	\caption{Wealth late in life.}
	\label{fig:latelife}
	\includegraphics{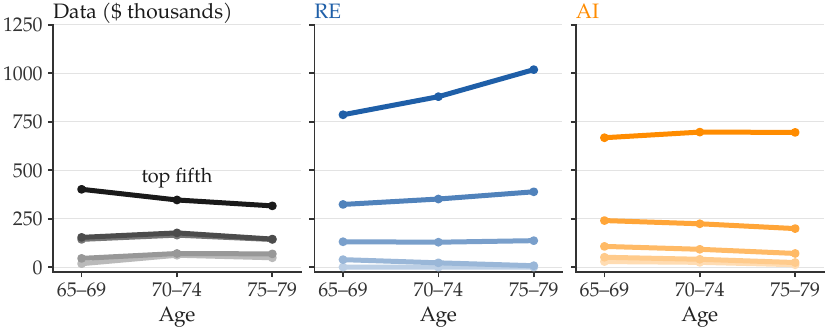}
	\floatnotes{Median net worth of retired households aged $65$ to $79$, by age and by fifth of Social Security and pension income, in thousands of 2001 dollars. Darker lines are richer fifths. Data: SCF 1998-2004.}
\end{figure}

\paragraph{Wealth late in life.}
Retirees in the data hold on to their wealth \citep{DeNardiFrenchJones2010, DeNardiFrenchJones2016}. Figure~\ref{fig:latelife} follows retired households from ages $65$ to $69$ to ages $75$ to $79$, by fifth of pension income.\footnote{
	The SCF is a repeated cross-section, so each age band is a different cohort. The model economies are stationary, so each band is a stage of one cohort's life.
}
In the SCF, median net worth is stable over these ten years in the middle fifth and declines slowly in the top fifth. In the rational economy, the top fifth keeps accumulating: rich rational retirees save for a bequest that is a luxury \citep{DeNardi2004}. The AI agent has no bequest parameter, yet rich AI retirees hold on to their wealth. They do not keep accumulating, which is closer to the data. In both economies the top fifth holds far more than in the SCF, about twice as much in the AI economy and two to three times as much in the rational one.\footnote{
	Part of the gap in levels is again the sample, which drops the top $5\%$ of net worth in the SCF and not in the model.
}
In the middle fifth, the rational economy is closer to the data. AI retirees in this fifth run their net worth down by a third over these ten years, while it is stable in the SCF and in the rational economy. At the bottom, the poorest fifth of rational retirees holds almost nothing, whereas it holds some wealth in the data and in the AI economy.

\subsection{Income Shocks}\label{sec:untargeted-shocks}

\begin{figure}[t]
	\centering
	\caption{Pass-through of permanent income changes.}
	\label{fig:passthrough}
	\includegraphics{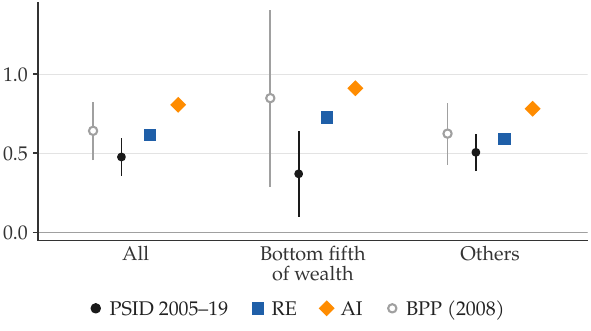}
	\floatnotes{Share of a permanent income change passed to consumption, with $95\%$ confidence intervals. We apply the same estimator on the PSID (2005-2019) and on both economies, observed as PSID waves. The hollow marks correspond to the published estimates of \cite{BlundellPistaferriPreston2008} using PSID in 1978-1992.}
\end{figure}

Next, we study how much of a permanent change in income households pass through to consumption, a measure of how well they are insured \citep{BlundellPistaferriPreston2008}. We apply the same estimator to the PSID and to both estimated economies: the covariance restrictions of \cite{BlundellPistaferriPreston2008}, in the ratio form of \cite{KaplanViolante2010}, for two-year changes. Figure~\ref{fig:passthrough} shows the estimates. In the PSID, $0.48$ of a permanent income change is passed to consumption.\footnote{
	We use the PSID waves of 2005 to 2019. The estimator is applied to household income before taxes and including transfers, and nondurables and services other than housing. The estimate of \cite{BlundellPistaferriPreston2008} for 1978 to 1992, with after-tax income and imputed consumption, is $0.64$. Neither economy has a transitory earnings shock, so the pass-through of transitory changes, $-0.10$ in the PSID, has no corresponding model counterpart.
}
The rational household passes through $0.61$: as in \cite{KaplanViolante2010}, the incomplete-markets model leaves households less insured than the data suggest. The AI household passes through $0.81$. Both are too high, and the AI household is farther from the data. The ranking is the same among the least wealthy fifth of households.

This is the AI economy's clearest miss among the untargeted moments. AI households hold more liquid wealth than rational households, and yet they are less insured against permanent changes in income: their consumption follows their current income more closely. The same pattern holds over the life cycle, where consumption inequality rises with age by far more in the AI economy than in the rational economy and in the data.\footnote{
	Between ages $25$ to $29$ and $55$ to $59$, the variance of log consumption rises by $0.02$ in the CEX, by $0.19$ in the rational economy and by $0.44$ in the AI economy, while the variance of log income rises by $0.32$ in the CEX and by $0.34$ in both economies. CEX 1996-2012, with cohort effects removed. Published estimates of the rise in the variance of log consumption to the mid-fifties range from $0.07$ \citep{HeathcotePerriViolante2010} to $0.19$ \citep{DeatonPaxson1994}.
}
One candidate reason is that AI households differ in how much they save, which also spreads their wealth at retirement in Figure~\ref{fig:retirement}. If so, the differences in saving that help the AI economy on wealth at retirement hurt it on consumption inequality.

\section{Consumption Puzzles}\label{sec:results}

This section presents the main results of the paper. Successive generations of rational expectations models of household consumption have been developed to match facts that the previous one missed, and in Section~\ref{sec:untargeted} we showed how much of household behavior the rational model now accounts for. Nonetheless, a core set of facts has resisted it throughout. Households cut their spending sharply in the month in which their unemployment benefits run out, even though they have known this date since they lost their job. They spend a payment when the money arrives, even when they have known about it well in advance, and they spend a large part of a windfall even when it is large. Their spending out of a transfer depends on the form in which the transfer arrives. And they draw on their retirement savings when their income falls, at every level of income. We refer to such facts as consumption puzzles: features of household behavior that the rational model misses as a class, and not only in one calibration. In this section, we ask whether AI households provide a closer match to these empirical consumption puzzles where rational households do not.

The literature has typically addressed these puzzles one at a time. Present bias or myopia can explain the fall in spending when benefits end \citep{GanongNoel2019}. Households that consume their current income can explain the response to predictable payments \citep{CampbellMankiw1989}. And mental accounting can explain why transfers are not treated like cash \citep{ShefrinThaler1988}. These departures from the rational benchmark are often designed with a particular puzzle in mind, and a parsimonious model that matches all of these facts remains a challenge.\footnote{
	Present bias accounts for several of these puzzles at once. In a two-asset model, it generates high marginal propensities to consume and credit card borrowing by households that hold illiquid wealth \citep{LaibsonMaxtedMoll2025}, and it is the explanation of \cite{GanongNoel2019} for the fall in spending when benefits end. A present-biased household still has a single budget constraint, however, and it would therefore spend the same share of each of the three cards in Section~\ref{sec:results-fungibility}.
}
We show that the AI economy accounts for all four puzzles with a single decision rule, and none of the results in this section is targeted. We use the economy of Section~\ref{sec:calibration-estimation}, which we estimate in the same way as the rational economy and using the same moments of household balance sheets. None of the targeted moments measures a response to a change in income.

We find that the AI economy is closer to the data than the rational economy on each of the four puzzles (Table~\ref{tab:puzzles}). First, when unemployment benefits run out, monthly spending falls by $13.2\%$ in the data, by $1.5\%$ in the rational economy and by $14.6\%$ in the AI economy (Section~\ref{sec:results-ui}). Second, AI households wait for the money before they spend a payment that they have known about in advance, and they spend a large part of a large windfall within a year. Rational households do neither. And where the rational economy matches the data, as it does for the share of an unexpected $\$500$ that is spent on arrival, the AI economy does about as well (Section~\ref{sec:results-windfalls}). Third, AI households spend a transfer that expires or loses value faster than cash, as households in the data do, whereas the design of a transfer makes no difference to rational households (Section~\ref{sec:results-fungibility}). Fourth, AI households withdraw from their retirement accounts at every level of income, as in the data, while only the rational households with the lowest incomes do (Section~\ref{sec:results-retirement}).

Each of the following subsections studies one puzzle. We reproduce the design of the paper that documents it in both economies, and where applicable we end by asking AI households what they expect or why they act as they do.

The AI economy does not match the data everywhere. We collect its misses in Section~\ref{sec:results-stock}, where we also discuss the concern that the language models recall the studies that document these puzzles.

\begin{table}[t]
	\centering
	\caption{Consumption puzzles: data and model.}
	\label{tab:puzzles}
	\small
	\begin{tabular}{l c c c}
	\toprule
	 & Data & RE & AI \\
	\midrule
	\multicolumn{4}{l}{\emph{Job loss and the end of unemployment benefits}} \\
	Change in monthly spending at job loss (\%) & $-7.0$ & $-1.8$ & $-11.5$ \\
	Change in monthly spending when benefits end (\%) & $-13.2$ & $-1.5$ & $-14.6$ \\
	\addlinespace
	\multicolumn{4}{l}{\emph{Windfalls}} \\
	Spending per dollar of a dividend known in advance in the quarter it arrives & $0.26$ & $0.03$ & $0.25$ \\
	Share of a windfall above $\$8{,}300$ spent within a year & $0.51$ & $0.05$ & $0.33$ \\
	Share of an unexpected $\$500$ spent in the quarter it arrives & $0.24$ & $0.22$ & $0.26$ \\
	\addlinespace
	\multicolumn{4}{l}{\emph{Fungibility and transfer design}} \\
	Card that expires minus cash-like card, share spent in the first week & $0.10$ & $0$ & $0.12$ \\
	Card that loses value minus cash-like card, share spent in the first week & $0.30$ & $0$ & $0.28$ \\
	\addlinespace
	\multicolumn{4}{l}{\emph{Retirement account withdrawals}} \\
	Withdrawing after a fall in income, upper half of incomes (\%) & $26$ & $4$ & $14$ \\
	Withdrawing in a year without a fall in income, upper half of incomes (\%) & $11$ & $0.3$ & $12$ \\
	Withdrawn a year per $\$100$ of labor income (\$) & $1.10$ & $0.50$ & $1.30$ \\
	\bottomrule
	\end{tabular}
	\floatnotes{Job loss: \cite{GanongNoel2019}, households that remain unemployed. Windfalls: Alaska's dividend, \cite{Kueng2018}, nondurables; lottery winners in Norway, \cite{FagerengHolmNatvik2021}; the 2001 tax rebate, \cite{JohnsonParkerSouleles2006}, in the trimmed sample of \cite{KaplanViolante2014}, nondurables. Transfer design: \cite{BoehmFizeJaravel2025}; spending in the first week per dollar of the card, as a difference from the card that works like cash; the AI column is the spending that AI households plan. Retirement accounts: \cite{ArgentoBryantSabelhaus2015}, households under $55$. In the AI column, the job-loss rows are for households that are asked in every month of benefits. The dividend row is the coefficient of the regression of \cite{Kueng2018} for the AI economy as a whole; it is $0.03$ for the regular type and $0.83$ for the impatient type.}
\end{table}

\subsection{Job Loss and the End of Unemployment Benefits}\label{sec:results-ui}

\cite{GanongNoel2019} use bank account data to study the spending patterns of households after job loss. Importantly, when a household loses its job, it knows from the outset when its unemployment benefits will end, since unemployment insurance (UI) schedules are published and known in advance. During a long unemployment spell, income falls twice: when the job is lost and when benefits run out. The striking empirical fact is that spending falls both times. Among households that remain unemployed, it falls by $7\%$ at job loss, by less than one percent per month while benefits are paid, and by $13\%$ in the month in which benefits stop.
The first fall is not a puzzle, because losing a job is a shock. The second fall is, because the household has known this date since it lost its job.

\paragraph{Why the rational model misses.}
A forward-looking rational household adjusts its consumption when news arrives. It cuts its spending when it loses its job, and then a little more in each month without work, since every such month makes it more likely that the spell will outlast the benefits. In the month in which benefits stop, the household learns nothing new, and so its spending has no reason to change.\footnote{Borrowing constraints, the rational model's usual explanation for why spending follows income, do not help here. To prepare for a fall in income, a household needs to save, not to borrow, and \cite{GanongNoel2019} show that even a household without assets and without credit cuts its spending while benefits are paid.}

This puzzle is hard for any rational model to explain because there are two cliffs in spending, and matching them effectively requires opposite kinds of households. The fall at job loss is small relative to the income that is lost: spending falls by $7\%$ when income falls by a sixth. Households cushion most of the loss, so they must be patient enough to hold a buffer. The fall at exhaustion is instead large. Households arrive at their last month of benefits without having saved for a date that they knew, which requires extreme impatience. In the model of \cite{GanongNoel2019}, only a monthly discount factor near $0.6$ concentrates the fall in the month in which benefits stop, and a household this impatient does not hold a buffer when it loses its job either. Estimated to the path of spending, their rational model matches the fall at job loss and has no fall at exhaustion. Their solution is a model with two kinds of households: three quarters are rational, and one quarter have a present bias so strong that they consume their income month by month.

\paragraph{Design.}
We follow the design of \cite{GanongNoel2019}. In both economies, we select all households that lose their job and are still unemployed ten months after their first month of benefits, and we follow their nondurable consumption starting five months before that month. The experiment requires no intervention, because job loss and unemployment insurance are part of the environment (Section~\ref{sec:calibration-ui}).

\begin{figure}[t]
	\centering
	\caption{Spending after job loss.}
	\label{fig:jobloss}
	\includegraphics{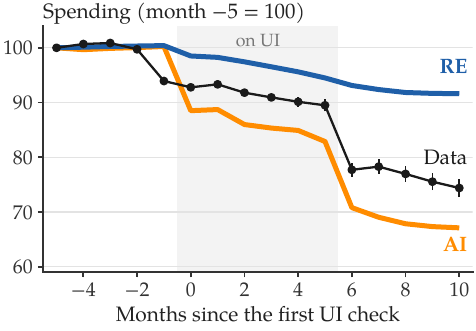}\hfill
	\includegraphics{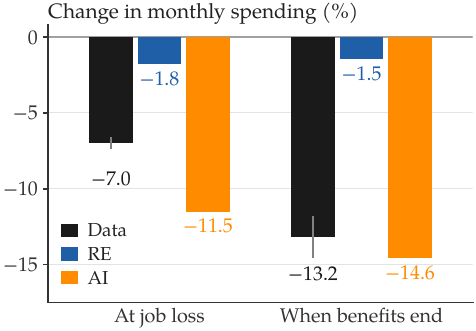}
	\floatnotes{Nondurable spending of households that lose a job and remain unemployed, by month since the first month of unemployment benefits; benefits are paid for six months (shaded). Left: mean spending, relative to five months before the first month of benefits. Right: the change from two months before the first month of benefits to that month, and from the last month of benefits to the month after. AI households are asked in every month of benefits, and each month's answers are their policy in that month. Data: \cite{GanongNoel2019}, bank account data for 2014-2016, states with six months of benefits, with $95\%$ confidence intervals.}
\end{figure}

\paragraph{Results.}
Figure~\ref{fig:jobloss} shows the average path of spending in the data and in the two economies. The rational economy misses both spending cliffs: spending falls by $1.8\%$ at job loss, compared to $7.0\%$ in the data. It then declines smoothly, by about one percent per month. When benefits end, it falls by $1.5\%$, which is little more than in the month before. Ten months into the spell, a rational household that is still unemployed spends $92\%$ of what it spent before it lost its job, although its income is only $54\%$ of what it was.

The rational household responds little to a job loss because the loss is small relative to its lifetime resources. A spell lasts five months on average, and earnings return to their previous level once it ends. The household also has a credit line and an illiquid account to draw on. \cite{GanongNoel2019} conjecture that a household as in \cite{KaplanViolante2014}, which can draw on its illiquid account, would not cut its spending sharply at exhaustion. Our rational economy confirms this. Low liquid wealth does not change the result either: among the third of households with the least liquid wealth, spending falls by $0.3\%$ at exhaustion in the rational economy and by $20\%$ in the data.

The AI economy has both cliffs. Spending falls by $11.5\%$ at job loss, compared to $7.0\%$ in the data, and by $14.6\%$ in the month in which benefits end, compared to $13.2\%$. The AI economy also matches which households cut the most. As in the data, the fall at exhaustion is about twice as large for the third of households with the least liquid wealth as for the third with the most, and it is large even for the latter.\footnote{
	From the lowest to the highest third of liquid wealth, spending falls by $23.0\%$, $11.6\%$ and $10.5\%$ in the AI economy, compared to $19.6\%$, $12.7\%$ and $9.4\%$ in the data.
}
The AI household responds too strongly, however. Its first fall is too large, and it also cuts its spending by more than households in the data while benefits are paid: ten months into the spell, spending is $67\%$ of its level before the job loss, compared to $74\%$ in the data.

The fall when benefits end does not come from the impatient type alone. \cite{GanongNoel2019} match the two cliffs with a quarter of strongly present-biased households, a share close to our estimated share of impatient households, $\pi = 0.27$. In the AI economy, however, spending falls by $10.6\%$ when benefits end among households of the regular type, and by $24.7\%$ among households of the impatient type. An economy of regular AI households alone would therefore still have a cliff about as large as in the data, whereas the rational economy has none.

The two economies also differ in how households finance the unemployment spell. The rational household uses its balance sheet to protect spending by running down its liquid wealth, borrowing, and using withdrawals from the illiquid account. The AI household mainly cuts its spending instead. It borrows little, and its withdrawals from the illiquid account rise by less than in the rational economy. Households in the data do both, so on borrowing and withdrawals the rational economy is somewhat closer to the data than the AI economy.\footnote{
	Appendix~D.2 reports borrowing, withdrawals and liquid balances during the spell in both economies and in the data.
}

\paragraph{Beliefs and reasons.}
Why does spending fall on a date that households knew in advance? One explanation is that they did not expect to still be unemployed on that date. Job seekers are too optimistic about finding work, and they do not revise their expectations as a spell lengthens \citep{Spinnewijn2015, MuellerSpinnewijnTopa2021}. \cite{GanongNoel2019} find, however, that optimism of a plausible size cannot account for the fall. A second explanation is that households might have correct beliefs but do not act on them, e.g.\ as a present-biased household would.

Choice data alone often cannot separate mechanisms that predict the same path of spending, which has motivated surveys that elicit expectations and motives directly \citep{Manski2004, HaalandRothWohlfart2023, ColarietiMeiStantcheva2024}. Unlike a rational household, the AI agent can be asked such questions after its decision, at any state. These answers must of course be interpreted with care. Like the motives that people report in surveys, an AI agent's stated reasons are given after the fact, and they need not describe the computation behind its decision.

\begin{figure}[t]
	\centering
	\caption{Reading the stated information, and reasons, at the end of unemployment benefits.}
	\label{fig:beliefs-reasons}
	\includegraphics{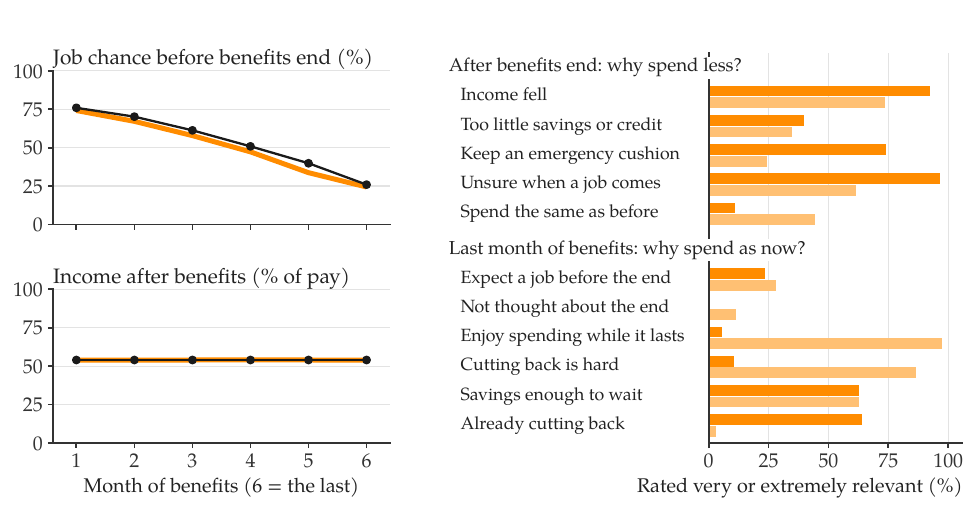}
	\floatnotes{AI households. Left: the stated chance of finding a job before benefits end and the income expected once they end, by month of benefits, against their values in the environment, which the prompt states (black), with $95\%$ intervals clustered by language model and grid state. Right: the share that rates each reason very or extremely relevant, by type.}
\end{figure}

We ask each AI household how likely it is to find a job before its benefits run out and what income it expects once they end (left panel of Figure~\ref{fig:beliefs-reasons}). AI households track the environment's true values closely, and in fact they err slightly on the side of pessimism, not optimism. The fall in spending at UI exhaustion therefore doesn't appear to be the result of misreading or ignoring the environment that is stated in the prompt. We also ask AI households to rate possible reasons for their decisions (right panel). In both types, almost no household says that it had ``not thought about the end'' of benefits. AI households explain the fall at exhaustion with the drop in current income and with uncertainty about finding a job. They explain why they did not cut earlier with a preference for spending now (the impatient type) or with savings to draw on (the regular type). The AI household therefore fits the second explanation above: it holds correct beliefs about the end of its benefits, and it does not act on them as a rational household would.

\subsection{Windfalls and Intertemporal MPCs}\label{sec:results-windfalls}

The next consumption puzzle concerns how much of a windfall households spend, and when. This response is one of the central successes of the rational model: the model of \cite{KaplanViolante2014} is built to explain why households spend a quarter of a tax rebate in the quarter in which they receive it. We therefore ask two questions. First, does the AI household do as well as the rational household where the rational household matches the data? This is the case for the marginal propensity to consume and for the path of spending over time. Second, does the AI household do better where the rational household does not? This is the case for large windfalls and for payments that are known in advance.

\begin{figure}[t]
	\centering
	\caption{How much of $\$500$ is spent?}
	\label{fig:mpc}
	\includegraphics{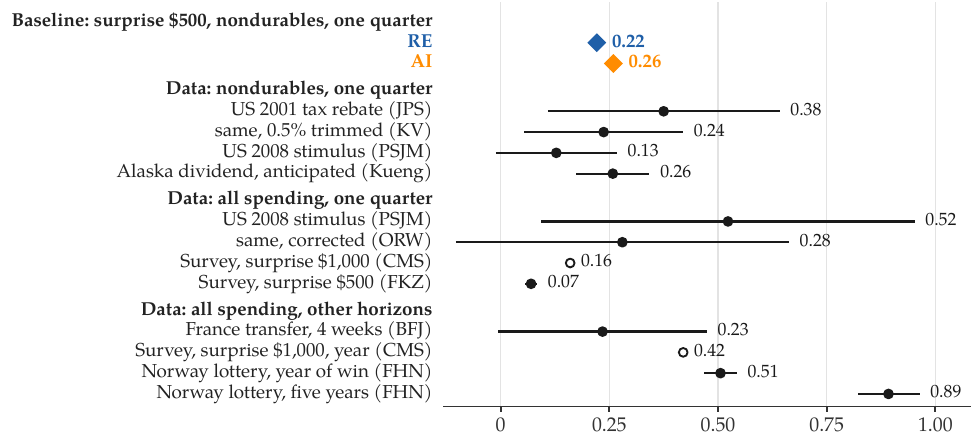}
	\floatnotes{Share of a payment spent, with $95\%$ confidence intervals; hollow marks are surveys of planned spending. In both economies, we consider a surprise $\$500$ at the start of a quarter, and we focus on nondurable spending in that quarter, for the same households with and without the payment. \cite{JohnsonParkerSouleles2006}; \cite{KaplanViolante2014}, Table I; \cite{ParkerSoulelesJohnsonMcClelland2013}; \cite{Kueng2018}; \cite{OrchardRameyWieland2025}; \cite{ColarietiMeiStantcheva2024}; \cite{FusterKaplanZafar2021}; \cite{BoehmFizeJaravel2025}; \cite{FagerengHolmNatvik2021}.}
\end{figure}

\paragraph{The marginal propensity to consume.}
In our baseline experiment, a household receives an unexpected payment of $\$500$, and we compare its spending with that of the same household without the payment. Figure~\ref{fig:mpc} compares the two economies with published estimates. The rational household spends $0.22$ of the payment on nondurables in the quarter in which it arrives. The rebate coefficient of \cite{JohnsonParkerSouleles2006} is $0.38$, and it is $0.24$ in the trimmed sample that \cite{KaplanViolante2014} target. The AI household spends $0.26$, which is in the middle of the published estimates and about as close to them as the model that was built to match them.

\begin{figure}[t]
	\centering
	\caption{Spending out of a windfall, by year and by size.}
	\label{fig:windfall}
	\includegraphics{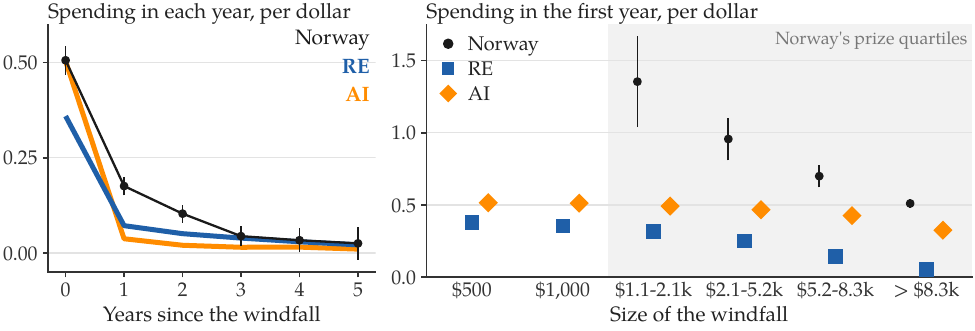}
	\floatnotes{Left: spending per dollar in each year after a windfall. Right: spending per dollar in the first year, by the size of the windfall. Data: lottery winners in Norway, \cite{FagerengHolmNatvik2021}, Figure 2 and Table 5, with $95\%$ confidence intervals; the shaded groups are the quartiles of their prizes. Both economies: surprise payments of each size ($\$500$ on the left), the same households with and without the payment, in 2001 dollars. Norway's prizes are in US dollars as reported.}
\end{figure}

\paragraph{The path of spending.}
The path of spending over the years after a windfall is summarized by the intertemporal marginal propensities to consume, which govern how a transfer propagates through the economy \citep{AuclertRognlieStraub2024}. \cite{FagerengHolmNatvik2021} follow lottery winners in Norway for five years. The left panel of Figure~\ref{fig:windfall} compares their spending with that of households in the two economies after a windfall of $\$500$. Lottery winners spend half of the prize in the year in which they win, and their response then decays quickly. In the first year, the AI household spends $0.50$, as in the data, while the rational household spends $0.36$. In later years, households in both economies spend less than the lottery winners: after five years, the winners have spent $0.89$ of the prize, the AI household $0.60$ and the rational household $0.57$.\footnote{
	Norway's first year is the calendar year of the win, half a year on average. In both economies years run from the payment.
}
The AI household therefore matches the path of spending over time as well as the rational household, and somewhat better in the first year.

\paragraph{The size of the windfall.}
The two economies differ sharply when the windfall is large. The right panel of Figure~\ref{fig:windfall} shows spending in the first year by the size of the windfall. Lottery winners in Norway spend a smaller share of a larger prize, but they spend a large share of every prize. They spend more than the prize itself in the smallest quartile of prizes, and still $0.51$ of it in the largest quartile, where prizes exceed $\$8{,}300$. In the rational economy, the response falls steeply with size. The rational household spends $0.38$ of $\$500$, $0.25$ of a windfall in the second quartile of prizes, and $0.05$ of a windfall in the largest quartile.

The reason is the illiquid account, which is the feature that makes the model of KV work. A small windfall is not worth the fixed cost of a deposit. It therefore stays in the liquid account, where it earns a negative return, and the household spends it. This is why the rational household spends a quarter of a rebate. A large windfall is worth the fixed cost. The household pays the cost and moves the windfall into the illiquid account, where it earns a higher return, and then consumes it slowly. To confirm that this mechanism accounts for the decline, we close the illiquid account by raising the fixed cost to $\$100{,}000$. The rational household then spends $0.52$ of a windfall of $\$25{,}000$ within a year, compared to $0.05$ with the account. The same mechanism that makes the rational household spend a small windfall makes it save a large one.

The AI household behaves differently. Its response declines slowly with size, as it does in Norway. The AI household spends $0.52$ of $\$500$, $0.47$ of a windfall in the second quartile of prizes, and $0.33$ of a windfall in the largest quartile. The AI household has the same two accounts and the same returns as the rational household, and it faces a fixed cost of similar size. Neither economy matches the spending out of Norway's smallest prizes, but the AI economy is closer to the data at every size. The appendix reports how spending out of a windfall varies across households with their liquid assets, age and income (Figures~\ref{fig:who-norway} and \ref{fig:who-france}).

\begin{figure}[t]
	\centering
	\caption{Spending out of a dividend known in advance.}
	\label{fig:alaska}
	\includegraphics{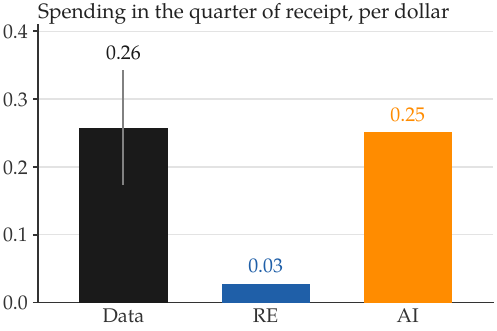}
	\floatnotes{Spending on nondurables in the quarter in which the dividend arrives, per dollar of dividend. Data: \cite{Kueng2018}, with a $95\%$ confidence interval. Both economies: the same regression, with a dividend of $\$2{,}000$ that is known in advance.}
\end{figure}

\paragraph{Payments known in advance.}
A particularly sharp test of forward-looking behavior is a payment that households know in advance. A rational household responds when it learns about the payment, and not when the money arrives. Every year, residents of Alaska receive a dividend from the state's oil fund. Its arrival is certain, and its size is known well in advance. \cite{Kueng2018} finds that they nonetheless spend $0.26$ of the dividend on nondurables in the quarter in which it arrives. A rational household that receives the same dividend spends $0.03$, since it has known about the payment for a year (Figure~\ref{fig:alaska}).

In the AI economy, we follow the design of \cite{Kueng2018}. The prompt states that a dividend of $\$2{,}000$ is paid in the first month of every year of age, without mentioning Alaska or the source of the payment, and we run his regression, which compares spending in quarters with and without the dividend. As a whole, households in the AI economy spend $0.25$ of the dividend in the quarter in which it arrives, close to the estimate for Alaska and far from the rational economy. This is the excess sensitivity of spending to predictable income \citep{CampbellMankiw1989}. Here we find it for an increase in income, and in Section~\ref{sec:results-ui} we found it for a fall.

\begin{figure}[t]
	\centering
	\caption{Why households respond.}
	\label{fig:reasons}
	\includegraphics{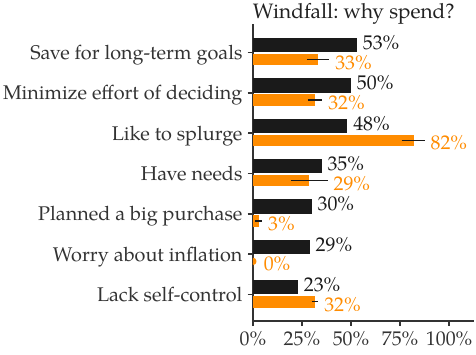}\hfill
	\includegraphics{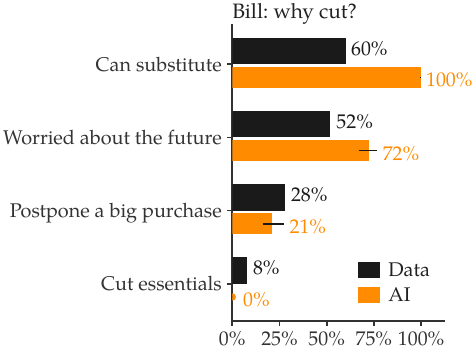}
	\floatnotes{Share of households that cite each reason for spending part of an unexpected $\$1{,}000$ (left) and for cutting spending to pay an unexpected bill of $\$1{,}000$ (right). Data: \cite{ColarietiMeiStantcheva2024}. AI households answer the same questions after their own decision; lines are $95\%$ intervals from resampling grid states.}
\end{figure}

\paragraph{Why households spend.}
\cite{ColarietiMeiStantcheva2024} ask US households why they would spend part of an unexpected payment of $\$1{,}000$, and why they would cut their spending to pay an unexpected bill of the same size. We ask AI households the same questions, in the wording of the survey, after they have made their own decision. Figure~\ref{fig:reasons} compares the answers.

The answers of AI households resemble those of the survey respondents, more so for the bill than for the windfall. When asked why they cut their spending to pay a bill, both groups rank the reasons in the same order. Most say that they can do without some purchases, fewer that they are worried about the future, and few that they postpone a large purchase. For the windfall, AI households overstate the wish to splurge ($82\%$ compared to $48\%$), and they understate saving for long-term goals and the wish to avoid deciding. Some of the differences reflect the environment $\mathcal E$, which has neither durable goods nor inflation: almost no AI household plans a large purchase, and none worries about inflation.

\subsection{Fungibility of Money and Transfer Design}\label{sec:results-fungibility}

In the rational model, ``a dollar is a dollar''. A household has one budget constraint, and a transfer matters only through the amount that it adds to this constraint. Fungibility of transfers is a particularly sharp prediction of the rational model and also one that is clearly violated in empirical choice data \citep{ShefrinThaler1988}. Fungibility also matters for policy. If money is fungible, the design of a stimulus payment does not matter. If it is not, the design itself becomes a policy instrument.

\begin{figure}[t]
	\centering
	\caption{Transfer design.}
	\label{fig:card}
	\includegraphics{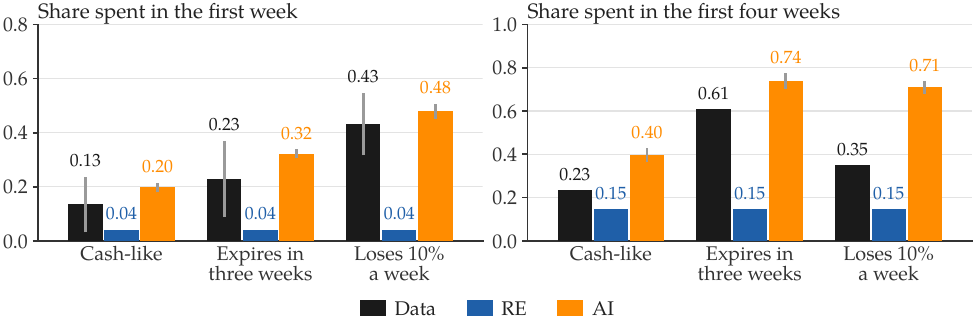}
	\floatnotes{Share of a transfer spent in the first week (left) and in the first four weeks (right), by the design of the card on which it is paid. Data: \cite{BoehmFizeJaravel2025}. AI: the spending that AI households plan over twelve weeks, at random states between ages $25$ and $59$. Lines are $95\%$ intervals, with standard errors clustered by household.}
\end{figure}

\cite{BoehmFizeJaravel2025} test fungibility in a randomized experiment. Customers of a French bank received $300$ euros on a prepaid card. Each customer was randomly assigned one of three card designs: a card that works like cash, a card whose unused balance expires after three weeks, and a card that loses $10\%$ of its unused balance every week. The outcome is the household's total spending, on any card or in cash, relative to a control group. The black bars in Figure~\ref{fig:card} show the results. Households spend the card that loses value right away, and they spend the card that expires before its deadline: the same $300$ euros generate more than twice as much spending within a month when they expire.

\paragraph{Why the rational model misses.}
These findings are a puzzle for the rational model because the transfer is small relative to what a household spends. Consider a rational household that spends more than $300$ euros in three weeks. If this household is given the expiring card, it simply uses the card to pay for purchases that it would have made anyway, and it keeps its cash. Its budget set is therefore the same as with the card that works like cash, and so is its spending. In the rational economy, every household spends more than the card's balance within three weeks, and all but $6\%$ of households spend more than the balance within one week. For the rational household, the three cards are therefore the same transfer. It spends $0.15$ of the transfer in the first month, regardless of the design (Figure~\ref{fig:card}).\footnote{
	The model's period is a month. For the first week, we divide the rational household's first-month response over the weeks of the month (Appendix~D.2).
}
No parameter of the rational model changes this result, because it does not depend on patience or on liquidity. The hand-to-mouth households in \cite{KaplanViolante2014} spend more of a transfer than other households, but they spend the same share of all three cards.

\paragraph{Results.}
We reproduce the experiment of \cite{BoehmFizeJaravel2025} in the AI economy. AI households receive $\$500$ on one of the three cards, which the prompt describes as the experiment described them to its participants. They plan their spending week by week, with and without the transfer, and the share of the card spent in a week is the difference between the two plans (orange bars in Figure~\ref{fig:card}).

AI households spend a card that expires or loses value sooner than cash, as households in the experiment do. In the first week, they spend $0.20$ of the card that works like cash, $0.32$ of the card that expires and $0.48$ of the card that loses value, compared to $0.13$, $0.23$ and $0.43$ in the experiment. Spending rises from one card to the next in the same order as in the experiment (left panel of Figure~\ref{fig:card}). Over four weeks, AI households also spend less of the card that loses value than of the card that expires, as in the experiment, although the difference is much smaller: $0.71$ against $0.74$, compared to $0.35$ against $0.61$ (right panel). For AI households, as for households in the experiment, money is therefore not fungible, and the design of a transfer matters.

\subsection{Retirement Account Withdrawals}\label{sec:results-retirement}

\begin{figure}[t]
	\centering
	\caption{Retirement account withdrawals.}
	\label{fig:retirement-accounts}
	\includegraphics{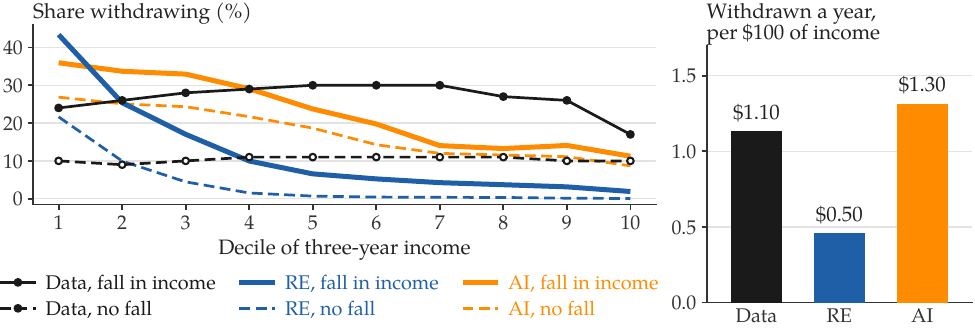}
	\floatnotes{Left: share of households that withdraw from their retirement accounts in a year, by decile of three-year average income, after a fall in income of at least $10\%$ (solid) and without one (dashed). Right: what households under $55$ withdraw in a year, per $\$100$ of labor income. Data: \cite{ArgentoBryantSabelhaus2015}, Tables 7 and 9, tax units under $55$ with retirement accounts, 2004-2010; on the right, the mean of 2004, 2007 and 2010. Both economies: households aged $24$ to $54$ with illiquid wealth; a household withdraws in a year if its withdrawals from the illiquid account exceed its deposits. The model's illiquid account pools housing with retirement accounts.}
\end{figure}

Retirement accounts are designed to be illiquid. In the US, a household that withdraws before the age of $59\frac{1}{2}$ typically pays income tax on the withdrawal and a penalty of $10\%$. Many households withdraw nonetheless. \cite{ArgentoBryantSabelhaus2015} study households under $55$ with retirement accounts in tax records from 2004 to 2010. In a given year, $13\%$ of these households withdraw money from their accounts. Figure~\ref{fig:retirement-accounts} shows three features of these withdrawals. First, they are not confined to the poor. After a fall in income of at least $10\%$, $27\%$ of households in the lower half of the income distribution withdraw, and so do $26\%$ in the upper half. Second, withdrawals are not confined to bad years. In a year without a fall in income, a tenth of households withdraw, at every level of income. Third, they are not small. Households under $55$ withdraw $\$1.10$ per year for every $\$100$ of labor income.

\paragraph{Why the rational model misses.}
In the rational model, a withdrawal costs the household the fixed cost and the higher return on the account. Rational households therefore withdraw only when they have exhausted their liquid wealth and their credit, and their consumption would otherwise fall sharply. Most households in this situation have low incomes, and households with a high income are rarely in it. Withdrawals therefore decline steeply with income in the rational economy, which they do not in the data. After a fall in income, $43\%$ of rational households in the lowest income decile withdraw, compared to $2\%$ in the highest. In the data, these shares are $24\%$ and $17\%$.

A lower fixed cost would raise withdrawals at every level of income, but the hand-to-mouth share would then fall below the data. The fixed cost is the reason that a third of rational households are hand-to-mouth even though they hold illiquid wealth, and it is estimated to match this share. The rational model therefore has difficulty matching withdrawals and the hand-to-mouth share at the same time.

\paragraph{Results.}
The AI economy reproduces all three features. First, after a fall in income, $14\%$ of AI households in the upper half of the income distribution withdraw, compared to $26\%$ in the data and $4\%$ in the rational economy. Even in the highest income decile, $11\%$ of AI households withdraw. Second, in a year without a fall in income, $12\%$ of AI households in the upper half of the income distribution withdraw, compared to $11\%$ in the data and $0.3\%$ in the rational economy. Third, AI households withdraw $\$1.30$ per year for every $\$100$ of labor income, compared to $\$1.10$ in the data and $\$0.50$ in the rational economy.

Both economies predict too many withdrawals at the lowest incomes. In the lowest income decile, about four in ten households withdraw after a fall in income in either economy, compared to a quarter in the data. Withdrawals decline less steeply with income in the AI economy than in the rational economy, but they still decline by more than in the data. A fall in income also raises withdrawals by less in the AI economy than in the data, where it raises the share of households that withdraw by about $15$ percentage points at every level of income.

\begin{figure}[t]
	\centering
	\caption{Eliciting stated reasons for retirement account withdrawals.}
	\label{fig:retirement-purpose}
	\includegraphics{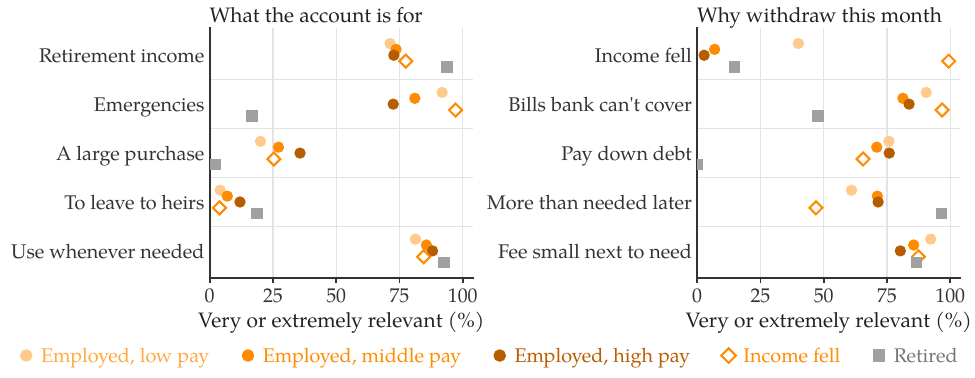}
	\floatnotes{AI households that withdraw from their illiquid account: the share that rates each purpose of the account (left) and each reason for the withdrawal (right) very or extremely relevant, by group.}
\end{figure}

\paragraph{Stated reasons for the withdrawals.}
Why do households with high incomes pay a fixed cost to draw on their illiquid savings in ordinary years? As for the previous puzzles, and with the same caveats, we ask AI households that withdraw what they see as the purpose of the illiquid account and why they withdraw (Figure~\ref{fig:retirement-purpose}). AI households of working age that withdraw do not see the account as retirement savings only. Most of them also see it as a reserve for emergencies and for general liquidity needs, and few cite large purchases or bequests. As reasons for the withdrawal, households whose income fell cite the fall in income. Employed households with high incomes almost never do. They withdraw to cover current bills for which they lack liquid funds and to pay down high-interest bank debt, and most of them say that the fixed cost is small relative to the transfer. Consistent with these reasons, three quarters of employed AI households that withdraw have negative liquid balances in the month of the withdrawal. The rational household withdraws only once it has exhausted its credit, whereas the AI household withdraws to avoid or to repay expensive debt.

\subsection{Taking Stock}\label{sec:results-stock}

The AI economy comes closer to the data than the rational economy on all four consumption puzzles, although none of its parameters is fit to a spending response. Figure~\ref{fig:puzzles-by-model} breaks down the ten statistics of Table~\ref{tab:puzzles} by language model. The four models differ in magnitudes, but they tend to depart from the rational economy in the same direction.

\paragraph{Is the AI household simply spending its income?}
If AI households simply spent their income as it arrives, their spending would fall when benefits end and rise when a payment arrives. This is not what most AI households do. Such a household would spend all of an unexpected payment. The AI household spends $0.26$ of $\$500$ in the first quarter, about as much as the rational household. Over working life, its consumption and its saving rates are close to those of the rational household (Section~\ref{sec:untargeted-consumption}), and it accumulates illiquid wealth for retirement. The exception is the response to a payment known in advance, which we discuss below. Otherwise, the AI household behaves like the rational household where that household matches the data, and departs from it where households in the data do.

\paragraph{Where the AI economy misses.} We highlight four aspects where the AI economy departs from the data. First, AI households respond too strongly to changes in their income. Their spending falls by more than in the data at job loss, and by $6.4\%$ while benefits are paid, compared to $3.5\%$. They also pass $0.81$ of a permanent change in income into consumption, compared to $0.48$ in the data (Section~\ref{sec:untargeted-shocks}). Second, AI households use their balance sheets less than households in the data when they lose their job. They mainly cut their spending, whereas households in the data also borrow and withdraw more from their retirement accounts (Section~\ref{sec:results-ui}).

Third, hand-to-mouth status is too persistent in the AI economy. \cite{AguiarBilsBoar2025} show that households with little liquid wealth tend to remain in this situation for many years. The rational economy has too little of this persistence, because rational households differ only in their histories of shocks, and the effect of a shock fades over time. The AI economy has too much. Ten years on, the poorest and the richest fifth of households by liquid wealth relative to income are still $33$ percentile ranks apart in the PSID, compared to $11$ in the rational economy and $55$ in the AI economy (Figure~\ref{fig:htm-persistence}). Fourth, in the AI economy, the response to a payment that is known in advance comes primarily from impatient households with no liquid assets, whereas households in Alaska respond at every level of liquid assets.

\paragraph{Memorization.}
A natural concern is that the language models have read the studies that document these puzzles and recall their results.
We cannot rule this out, but the bar for memorization to explain our results is higher than it may seem.
We never ask the AI agent about a study or for a statistic.
We describe the environment and the current state of one household, and we ask for the choices of this household in the current month: how much to spend, and how much to move between its accounts.
From these choices, we simulate every AI household over its entire life cycle, month by month, as in the rational economy.
Every number that we report is an aggregate moment of the resulting stationary distribution of heterogeneous AI households.
Households differ in their wealth, their income and their history, and they respond differently to the same event.
For example, consider a windfall that households have known about in advance.
In the quarter in which it arrives, AI households that hold no liquid assets spend $0.64$ of it on average, and those in the upper $60\%$ of liquid assets spend $0.02$.
It is the economy as a whole that spends $0.25$, compared to $0.26$ in the data.
To reproduce a published result from memory, a language model would therefore have to choose, household by household, the individual responses that add up to it, over a distribution of households that the simulation generates and no study reports.

\setcounter{topnumber}{1}
\setcounter{totalnumber}{1}
\section{Counterfactual: The Design of Unemployment Insurance}\label{sec:counterfactuals}

We now use both economies to study a counterfactual: the design of unemployment insurance. A government that insures workers against job loss chooses how generous benefits are, and it also chooses how they are paid. Benefits can be high for a short time or lower for a long time, and they can be constant, fall or rise over an unemployment spell \citep{ShavellWeiss1979, HopenhaynNicolini1997, KolsrudLandaisNilssonSpinnewijn2018}. We ask how a given budget for unemployment benefits should be paid out.  The answer depends on how households respond when their benefits change on a date that they know in advance. In the rational economy, as shown in Section~\ref{sec:results-ui}, it matters how much a program pays but hardly when, unlike in the data. In this sense, the rational economy is a poor guide to this counterfactual.

We proceed in three steps. First, we test both economies on episodes in which benefits changed and spending was measured. The AI economy responds about as much as households in the data, and the rational economy by a small fraction of this. We then compare five benefit schedules that cost the same, and a longer and a higher benefit in a slump. Our main finding is that the two economies come to opposite conclusions about how unemployment insurance should support spending in a slump. For the same budget, raising benefits increases household spending by more than extending them in the rational economy. In the AI economy, extending benefits increases spending by more, because it pays the long-term unemployed, whose spending has fallen the most. More generally, the design of unemployment insurance is nearly irrelevant in the rational economy, where only the budget of the program matters. In the AI economy, and in the data wherever spending has been measured, the design matters. Since the AI economy has no explicit preferences, one limitation of this analysis is that of course it cannot speak to welfare questions: unlike in the rational model, the counterfactual exercise is purely positive.

\subsection{Benefit Schedules}\label{sec:cf-schedules}

Let $\rho_k$ denote the after-tax income of a household in month $k$ of an unemployment spell, relative to its after-tax income when employed. We study schedules of the form
\begin{equation*}
	\rho_k = \underline \rho + \ell g^{k-1}
	\quad \text{for } k \leq K
	\qquad \text{and} \qquad
	\rho_k = \underline \rho
	\quad \text{for } k > K ,
\end{equation*}
where $\underline \rho = 0.54$ is the income of an unemployed household without benefits. A schedule has a level $\ell$, a length $K$ and a slope $g$. Today's schedule has $\ell = \xLevelToday$, $K = 6$ and $g = 1$: benefits last six months, and a household's income is $83\%$ of what it was when employed while they are paid and $54\%$ afterwards (Section~\ref{sec:calibration-ui}).

We compare today's schedule with four other ways of paying out the same budget. Benefits can be shorter and higher, with an income of $90\%$ for four months ($K = 4$), or longer and lower, with $77\%$ for twelve months ($K = 12$). They can start high and fall, from $92\%$ in the first month to $71\%$ in the sixth ($g = 0.85$), or start low and rise, from $78\%$ to $93\%$ ($g = 1.10$). In each case, we set the level $\ell$ so that the schedule pays the same amount per job loss as today's, $\xBenefitsToday$ months of pay on average.\footnote{
	The chance of finding a job in each month of a spell is the same under every schedule and in both economies (Section~\ref{sec:calibration-ui}). We do not model how benefits are financed.
}
The comparison is therefore budget neutral. The five schedules differ only in when the money is paid, and therefore in who receives it. A longer schedule pays less to households that find a job quickly and more to households that stay unemployed. We also change the level alone, to $\ell = \xLevelLower$ and $\ell = \xLevelHigher$, so that income on benefits is $76\%$ or $91\%$ for six months. These two schedules change the budget, and we use them to test both economies against the data.

Every household has the same history of job losses and job offers under every schedule and in both economies. The rational household solves its problem again under the new schedule. The prompt of the AI household states the new schedule in place of today's, and we ask for its decisions again.\footnote{
	We ask AI households again in every month of an unemployment spell. Employed and retired AI households keep their decisions under today's schedule. The simulations of this section use new sets of answers of the language models, so their numbers under today's schedule differ slightly from those of Section~\ref{sec:results-ui}.
}
No parameter is estimated again. In both economies, households do not search less when benefits are more generous, and prices are fixed. We therefore study what a schedule does to spending, and we do not compute welfare.

\subsection{Validation: Observed Changes in Benefits}\label{sec:cf-validation}

Most of these counterfactual UI schedules have never been observed. Before we compare them, we test both economies on changes in benefits that have been observed in the data, in episodes in which spending was measured. The literature provides empirical evidence both for households whose benefits end \citep{GanongNoel2019}, and from the federal supplements to unemployment benefits of 2020 and 2021 \citep{GanongGreigNoelSullivanVavra2024}. We run each of these episodes in both economies, and we select households and measure their spending as the study does. Importantly, neither economy was estimated on any of these responses.

\begin{figure}[t]
	\centering
	\caption{Fall in spending when benefits end vs.\ the share of income lost.}
	\label{fig:cf-validation}
	\includegraphics{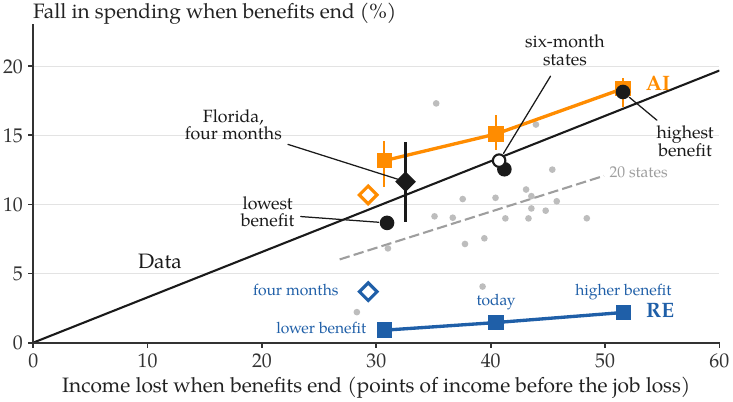}
	\floatnotes{Households that remain unemployed when benefits end. Income is paychecks plus benefits, as in the data. Black: \cite{GanongNoel2019}, with $95\%$ intervals; grey dots: the $20$ states of their Figure~5, comparable in slope only. Squares: each economy with an income on benefits of $76\%$, $83\%$ (today) and $91\%$ of pay; the AI economy pools four sets of answers, with $5$-$95\%$ bootstrap intervals. Open diamonds: Florida's schedule.}
\end{figure}

\paragraph{The size of a change in benefits.}
Our first test is whether spending falls by more when a household loses more income. \cite{GanongNoel2019} compare three groups of households, for whom benefits are a small, a medium and a large share of income, plus households in Florida, where UI benefits are lower and last four months. Empirically, the more income a group loses when its benefits end, the more its spending falls, by about $\xRay\%$ for every point of income lost (shown in Figure~\ref{fig:cf-validation}). We run the same comparison in both economies, using Florida's UI schedule and the three levels of benefits of Section~\ref{sec:cf-schedules}, which span the losses of income in the data. In the rational economy, spending barely falls, whatever the size of the loss: the spending drop is only about $1\%$ to $2\%$, compared to $\xDataFallLowest\%$ to $\xDataFallHighest\%$ in the data. In the AI economy, spending falls by $\xAiFallLower\%$ to $\xAiFallHigher\%$, and the fall rises with the income lost with a similar slope as in the data. When we use Florida's four months schedule of benefits (diamonds in Figure~\ref{fig:cf-validation}), spending falls by $\xAiFallFlorida\%$ in the AI economy and by $\xDataFallFlorida\%$ in the data. The AI economy misses for the group with the lowest income loss, which cuts its spending by $\xDataFallLowest\%$ in the data and by $\xAiFallLower\%$ in the AI economy.

\begin{figure}[t]
	\centering
	\caption{The federal supplements of 2020 and 2021.}
	\label{fig:cf-supplements}
	\includegraphics{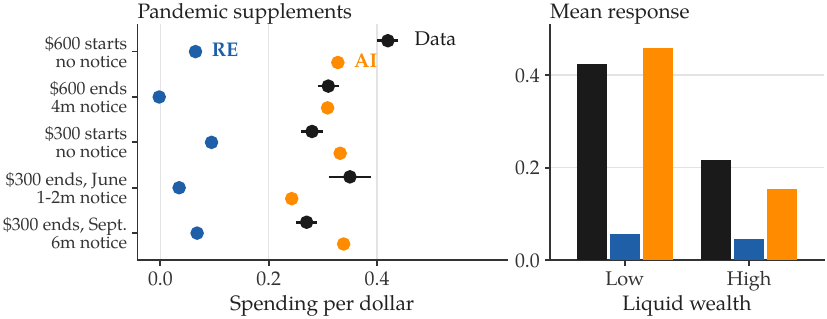}
	\floatnotes{Left: the change in spending per dollar of the change in income in the month in which a supplement starts or ends, for households on benefits relative to employed households. Right: the mean over the five dates by liquid wealth; each economy's households on benefits are split at their median, which is not the grouping of the data. Data: \cite{GanongGreigNoelSullivanVavra2024}, with $95\%$ intervals.}
\end{figure}

\paragraph{The date of a change in benefits.}
The second test is whether spending responds on the date on which benefits change, even when households have known this date for months. In 2020 and 2021, Congress added $\$600$ and later $\$300$ per week to unemployment benefits. The supplements started or ended on five dates, and households knew the three end dates one to six months in advance. In the data, this made no difference: on every date, households changed their spending by the same $\xSuppDataE$ to $\xSuppDataA$ of each dollar by which their income changed. We announce the same supplements, with their end dates, in both economies.\footnote{
	Our environment has neither the pandemic nor the high liquid balances of 2020 and 2021. In the AI simulation, households that a supplement never pays also change their spending a little, because two sets of answers of a language model at the same state differ. When these households keep their answers without the supplement, the AI household's five responses are between $\xSuppAiUntreatedMin$ and $\xSuppAiUntreatedMax$.
}
The rational household spends less than a tenth of each dollar when a supplement starts. When a supplement ends, its spending hardly changes. The AI household changes its spending by $\xSuppAiMin$ to $\xSuppAiMax$ of each dollar on all five dates (Figure~\ref{fig:cf-supplements}). As in the data, households with little liquid wealth respond the most: by $\xSuppAiLow$ of each dollar, compared to $\xSuppDataLow$ in the data and $\xSuppReLow$ in the rational economy (right panel).

Summing up, in these counterfactual UI design scenarios that correspond to schedules actually observed in the data, the AI matches the empirical spending patterns. These episodes cover benefits of different sizes and lengths, but not benefits that change from month to month, so the falling and the rising schedule below go beyond the observed evidence. Of course, since these studies are published and the model may recall them, we cannot rule out that generalization on unobserved schedules would not perform as well (Section~\ref{sec:results}).

\subsection{Varying the Level, Length and Slope of the UI Schedule}\label{sec:cf-design}

\begin{figure}[t]
	\centering
	\caption{Income and spending during an unemployment spell under different benefit schedules.}
	\label{fig:cf-design}
	\includegraphics{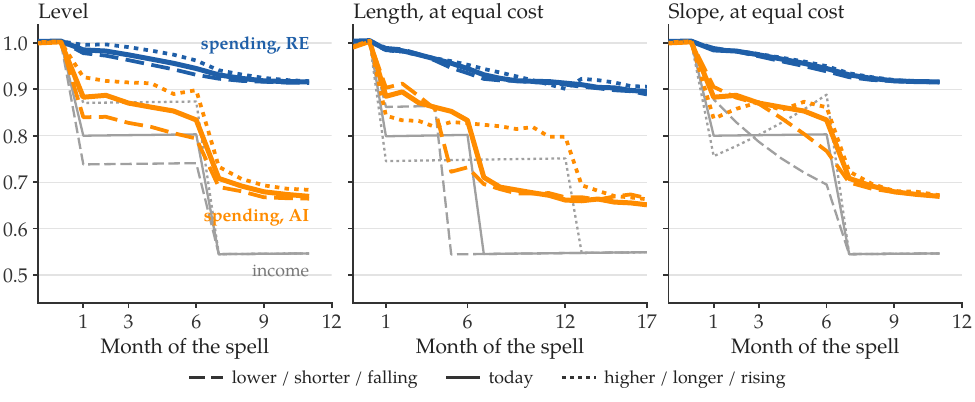}
	\floatnotes{Households that lose their job and remain unemployed. Grey: mean after-tax income under each schedule. Blue and orange: mean nondurable spending in the rational and in the AI economy. All series are relative to their level before the job loss. Left: an income on benefits of $76\%$, $83\%$ (today) and $91\%$ of pay for six months. Middle and right: the five schedules that cost the same.}
\end{figure}

Figure~\ref{fig:cf-design} shows the income (grey) and the spending (blue and orange) of a household that loses its job and stays unemployed under the schedules of Section~\ref{sec:cf-schedules}. The left panel changes the level of benefits, and with it the budget of the program. The middle and the right panel hold the budget fixed and change the length and the slope.

In the rational economy, the budget matters and the design does not. Higher benefits raise the spending of the unemployed in both economies (left panel).\footnote{
	Ten more points of replacement raise the spending of the unemployed, relative to before the job loss, by $\xReDropPerTenAll$ points in the rational economy and by $\xAiDropPerTenAll$ points in the AI economy. Estimates range from $0.8$ to $3.3$ points \citep{Gruber1997, BrowningCrossley2001, EastKuka2015}, so the AI economy responds by more than households in the data.
}
At a given budget, however, the blue lines lie on top of each other (middle and right panel). Whether benefits last four months or twelve, and whether they fall or rise, spending follows the same smooth path. Each schedule pays the same amount on average, and the rational household uses its own savings to turn this amount into the path of spending that it wants.

In the AI economy, spending follows income, so the design determines when spending falls. When benefits last four months, spending falls sharply after the fourth month. When they last twelve, it falls after the twelfth. When benefits fall from month to month, so does spending.\footnote{
	In the AI economy, spending falls by $\xAiFallShort\%$ after the fourth month under four months of benefits and by $\xAiFallLong\%$ after the twelfth under twelve. Under the falling schedule, it falls by $\xAiFallFalling\%$ when benefits end. Appendix Table~\ref{tab:cf-design} reports every schedule in both economies.
}

The design therefore determines which households are insured. Averaged over all unemployed households, spending in the AI economy is $\xAiDropAllToday\%$ to $\xAiDropAllRising\%$ below its level before the job loss under each of the five schedules, because they all pay the same amount. The long-term unemployed, who have been without a job for more than six months, spend $\xAiDropLongToday\%$ less than before the job loss under today's schedule and $\xAiDropLongLong\%$ less when benefits last twelve months. A longer and lower benefit moves insurance from short spells to long ones. At job loss, spending falls by $\xAiJobLossLong\%$ instead of $\xAiJobLossToday\%$, and in return the households whose spending has fallen the most are protected. In the rational economy, there is nothing to trade off, because the long-term unemployed have insured themselves. Their spending is $\xReDropLongToday\%$ below its earlier level under today's schedule and $\xReDropLongLong\%$ below with twelve months of benefits.

\subsection{Longer or Higher Benefits in a Slump}\label{sec:cf-stabilization}

\begin{figure}[t]
	\centering
	\caption{A higher or a longer benefit in a slump.}
	\label{fig:cf-stabilization}
	\includegraphics{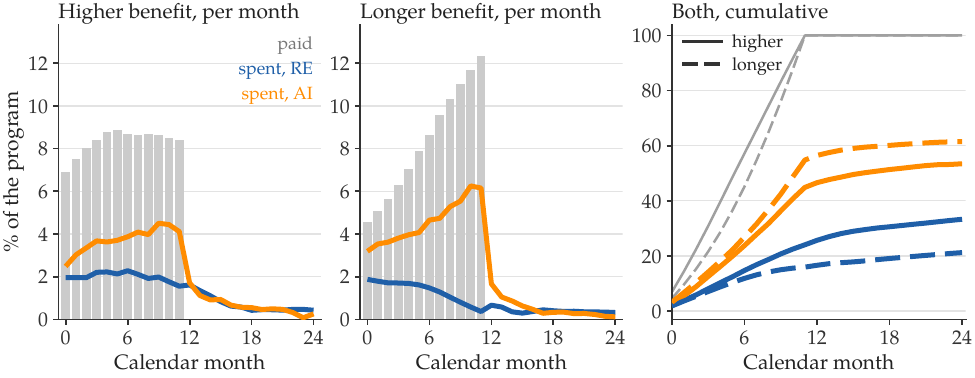}
	\floatnotes{Job finding is halved in months $0$ to $11$. Each series is the slump with a program less the same slump without it, over all households, in percent of the program's dollars. Left and middle: dollars paid in each month (bars) and additional spending (lines). Right: the shares of the program's dollars that have been paid (grey) and spent (colored).}
\end{figure}

In recessions, Congress has extended unemployment benefits, and it has raised them. We ask which of the two raises household spending by more per dollar. In both economies, we simulate a slump of twelve months, in which the chance of finding a job is half of what it normally is, and unemployment rises from $\xSlumpUnemployedStart\%$ to $\xSlumpUnemployedPeak\%$. When the slump begins, the government announces one of two programs, which lasts as long as the slump. The \emph{longer benefit} keeps paying households whose six months of benefits have run out. The \emph{higher benefit} raises benefits, so that a household that receives them has about the income that it had when employed. Both programs cost the same, $\$\xSlumpCost$ per working-age household.\footnote{
	The prompt of the AI household states the slump, the program and the months that remain. We ask again the AI households whose payments a program changes. Employed and retired AI households, who do not respond to the news of a program when we ask them, keep their decisions of the slump without a program. With the same rule in the rational economy, its two numbers below are $\xSlumpReKeptSpentLongerTwelve$ and $\xSlumpReKeptSpentHigherTwelve$.
}
Figure~\ref{fig:cf-stabilization} shows what each program pays out and how much more households spend, relative to the same slump without a program.

In the rational economy, spending has little to do with the payments. Households raise their spending when the program is announced. The additional spending does not grow as the payments grow, and nothing happens when the program ends. By the end of the slump, households have spent $\xSlumpReSpentLongerTwelve$ of each dollar of the longer benefit and $\xSlumpReSpentHigherTwelve$ of each dollar of the higher benefit.

In the AI economy, spending rises with the payments and falls when they stop. By the end of the slump, households have spent $\xSlumpAiSpentLongerTwelve$ of each dollar of the longer benefit and $\xSlumpAiSpentHigherTwelve$ of each dollar of the higher benefit. The AI economy spends two to three times as much of each dollar. More importantly, the two economies come to opposite conclusions about the two programs. In the rational economy, the higher benefit raises spending by more per dollar. In the AI economy, the longer benefit does. The longer benefit pays households whose benefits have run out. In the AI economy, their spending has fallen the most, and they spend the money. In the rational economy, they have prepared for the end of their benefits, and they save most of it.\footnote{
	Households whose benefits have run out when the program is announced account for $\xSlumpAiRunOutLongerTwelve$ of the $\xSlumpAiSpentLongerTwelve$ in the AI economy and for $\xSlumpReRunOutLongerTwelve$ of the $\xSlumpReSpentLongerTwelve$ in the rational economy.
}
The evidence of Section~\ref{sec:cf-validation} is on the side of the AI economy: households spent about $0.3$ of each dollar of the pandemic supplements in the month in which it was paid.

\subsection{Taking Stock}\label{sec:cf-stock}

The two economies come to opposite conclusions about the design of unemployment insurance. In the rational economy, households undo the timing of benefits with their own saving. Only the budget of a program matters, and in a slump a higher benefit raises spending by more per dollar than a longer one. In the AI economy, and in the data where spending has been measured, households spend benefits when they are paid. A longer benefit then protects the households whose spending has fallen the most, and in a slump it raises spending by more per dollar than a higher one.

\section{Conclusion}\label{sec:conclusion}

This paper proposes a method for estimating and simulating dynamic structural models in which we replace the rational-expectations policy function with simulated AI agents, using frozen pre-trained language models. We do this in the setting of a calibrated two-asset life-cycle model of household consumption and saving with unemployment risk, and we hold the resulting AI economy to the same standards as the rational economy: the same environment, the same targeted moments and the same untargeted data. The AI economy fits household balance sheets about as well as the rational economy. With no parameter fit to a response of spending to income, it also comes much closer to the data on a core set of consumption puzzles that the rational benchmark misses. We show how to use the resulting calibrated model to study positive counterfactuals on the design of unemployment insurance, a problem where the rational model is difficult to trust given its poor fit to the relevant behavioral responses in the data. The approach also has clear limits. AI households respond too strongly to lasting changes in income, the size of the results varies across language models, and the absence of explicit preferences is an obstacle to welfare analysis. Moreover, counterfactual analysis requires that the AI agents' mapping from a stated environment to choices continues to describe human behavior when policy changes, the counterpart of the preference invariance that \citet{LucasCritique1976} requires for a rational model. This assumption is testable through pre-registered human experiments in new policy regimes, which is a natural next step.

\newpage

\begingroup
\setstretch{1}
\bibliography{main}
\endgroup

\newpage
\appendix

\setcounter{figure}{0} \renewcommand{\thefigure}{A.\Roman{figure}}  \setcounter{subfigure}{0}   \setcounter{table}{0} \renewcommand{\thetable}{A.\Roman{table}}

\setcounter{section}{0}
\renewcommand{\thesection}{\Alph{section}}
\renewcommand{\thesubsection}{\thesection.\arabic{subsection}}
\renewcommand{\thesubsubsection}{\thesubsection.\arabic{subsubsection}}

\setcounter{equation}{0}
\renewcommand{\theequation}{A.\arabic{equation}}  \pagenumbering{arabic} \setcounter{page}{1}

\renewcommand{\thepage}{A.\arabic{page}} \singlespacing \setcounter{footnote}{0}

\onehalfspacing

\begin{table}[!htp]
	\centering
	\caption{Unemployment and UI: data and model.}
	\label{tab:ui}
	\small
	\begin{tabular}{l c c c}
	\toprule
	 & Data & RE & AI \\
	\midrule
	\multicolumn{4}{l}{\emph{Targeted}} \\
	Job losers unemployed, 1990-2019 (\%) & $3.05$ & $2.99$ & $3.01$ \\
	Insured unemployment, 1990-2019 (\%) & $2.31$ & $2.20$ & $2.21$ \\
	Slope of log job loss on log earnings, SIPP & $-0.51$ & $-0.48$ & $-0.48$ \\
	\addlinespace
	\multicolumn{4}{l}{\emph{Untargeted}} \\
	Unemployed at some point in the year (\%) & $10.2$ & $9.2$ & $9.3$ \\
	Weeks of UI per recipient & $14.4$ & $15.9$ & $15.9$ \\
	Recipients who exhaust benefits (\%) & $38$ & $24$ & $24$ \\
	Unemployed job losers drawing UI (\%) & $55$ & $71$ & $71$ \\
	\bottomrule
	\end{tabular}
	\floatnotes{BLS U-2 and Department of Labor, 1990-2019 averages; SIPP 2013-2016; CPS and Department of Labor, 2014-2016.}
\end{table}

\begin{table}[t]
	\centering
	\caption{What a benefit schedule buys.}
	\label{tab:cf-design}
	\small
	\setlength{\tabcolsep}{4.5pt}
	\begin{tabular}{l c cc cccc cccc}
	\toprule
	 & Benefits & \multicolumn{2}{c}{Data} & \multicolumn{4}{c}{RE} & \multicolumn{4}{c}{AI} \\
	\cmidrule(lr){3-4} \cmidrule(lr){5-8} \cmidrule(lr){9-12}
	 & per job & \multicolumn{2}{c}{drop (\%)} & \multicolumn{2}{c}{drop (\%)} & \multicolumn{2}{c}{per dollar} & \multicolumn{2}{c}{drop (\%)} & \multicolumn{2}{c}{per dollar} \\
	 & loss & all & long & all & long & 3 m. & 12 m. & all & long & 3 m. & 12 m. \\
	\midrule
	No benefits & $0.00$ &  &  & $8.0$ & $10.3$ &  &  & $30.6$ & $34.9$ &  &  \\
	Today & $1.06$ &  &  & $4.4$ & $8.7$ & $0.15$ & $0.23$ & $18.4$ & $32.3$ & $0.39$ & $0.45$ \\
	\quad as in the data &  & $11.0$ & $23.1$ & $3.7$ & $7.7$ &  &  & $16.4$ & $31.2$ &  &  \\
	\addlinespace
	\emph{Level} \\
	\quad lower & $0.80$ &  &  & $5.3$ & $9.1$ & $0.16$ & $0.22$ & $21.9$ & $33.2$ & $0.37$ & $0.44$ \\
	\quad higher & $1.35$ &  &  & $3.2$ & $8.1$ & $0.16$ & $0.25$ & $14.9$ & $30.8$ & $0.38$ & $0.45$ \\
	\addlinespace
	\emph{Length, at equal cost} \\
	\quad four months & $1.06$ &  &  & $4.5$ & $9.1$ & $0.13$ & $0.25$ & $19.2$ & $32.5$ & $0.35$ & $0.44$ \\
	\quad twelve months & $1.06$ &  &  & $4.1$ & $7.8$ & $0.19$ & $0.22$ & $18.5$ & $22.9$ & $0.36$ & $0.44$ \\
	\addlinespace
	\emph{Slope, at equal cost} \\
	\quad falling & $1.06$ &  &  & $4.6$ & $8.9$ & $0.14$ & $0.24$ & $19.2$ & $32.6$ & $0.36$ & $0.43$ \\
	\quad rising & $1.06$ &  &  & $4.3$ & $8.5$ & $0.17$ & $0.23$ & $19.3$ & $31.8$ & $0.36$ & $0.42$ \\
	\bottomrule
	\end{tabular}
	\floatnotes{Benefits per job loss: months of after-tax pay, for a household below the cap. Drop: the consumption drop of the unemployed in percent, over the first 24 months of a spell, for every household that loses its job; long: from the seventh month without a job. Per dollar: spending per dollar of benefits after 3 and 12 months, against no benefits. Data: \cite{GanongNoel2019}, households that stay unemployed, months 1 to 11; the row ``as in the data'' puts both economies on that definition. The AI economy pools four draws of the language models' answers for today's schedule, the lower level and the higher level; two draws of the language models' answers for the falling schedule, the rising schedule, four months, twelve months and no benefits. Intervals from a bootstrap over draws exist for today's schedule, the lower level and the higher level only.}
\end{table}

\begin{figure}[!htp]
	\centering
	\caption{The AI agent on the grid and in simulation.}
	\label{fig:grid-online}
	\includegraphics{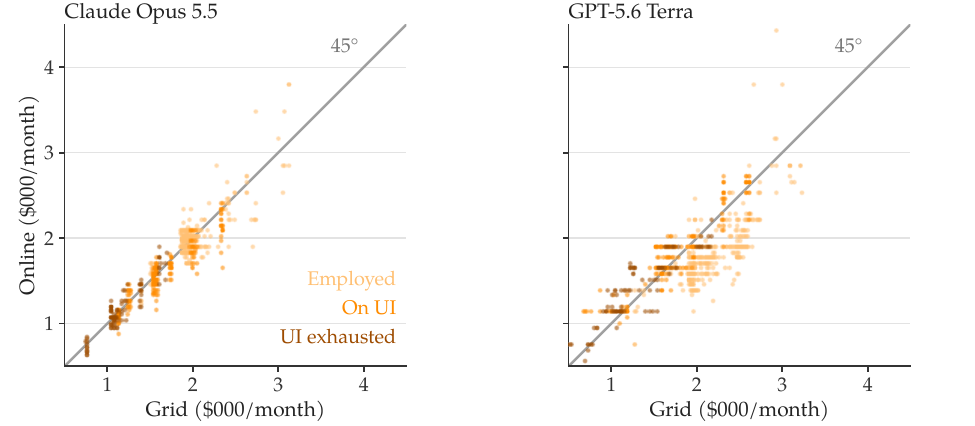}
	\floatnotes{Each dot is one month-by-month decision near age $40$, against the grid policy's consumption at the same state, in thousands of 2001 dollars a month.}
\end{figure}

\begin{figure}[!htp]
	\centering
	\caption{Consumption policy functions.}
	\label{fig:policy}
	\includegraphics{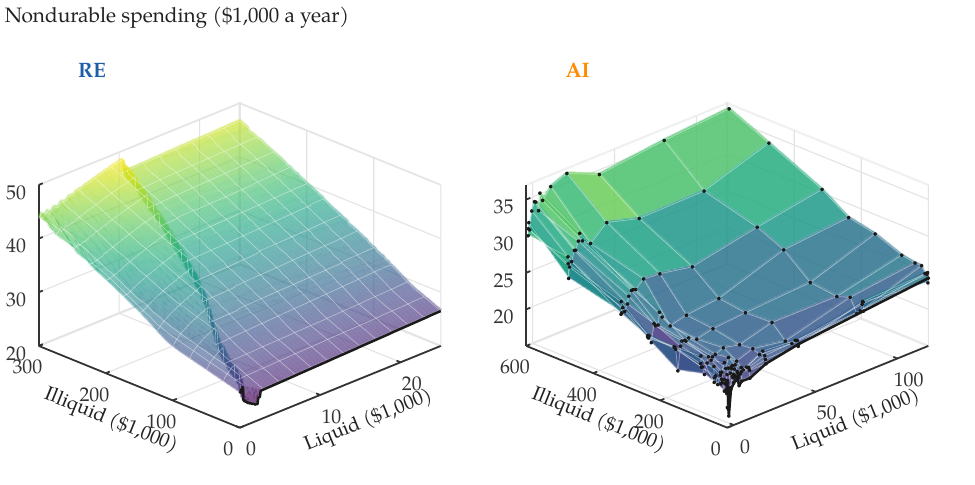}
	\floatnotes{Annual nondurable spending, in thousands of 2001 dollars, over liquid and illiquid wealth.}
\end{figure}

\begin{figure}[!htp]
	\centering
	\caption{Saving rates by long-run income.}
	\label{fig:saving-longrun}
	\includegraphics{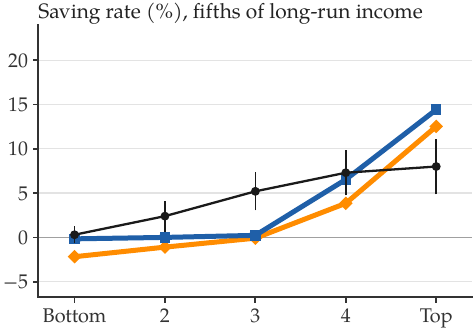}
	\floatnotes{Median saving rate of households aged $40$ to $49$, by fifth of long-run income, measured by earnings ten years earlier. Saving is active saving over five years, excluding capital gains, relative to disposable income. \cite{DynanSkinnerZeldes2004}, PSID 1984-1989, with $95\%$ confidence intervals.}
\end{figure}

\begin{figure}[!htp]
	\centering
	\caption{The consumption puzzles by language model.}
	\label{fig:puzzles-by-model}
	\includegraphics{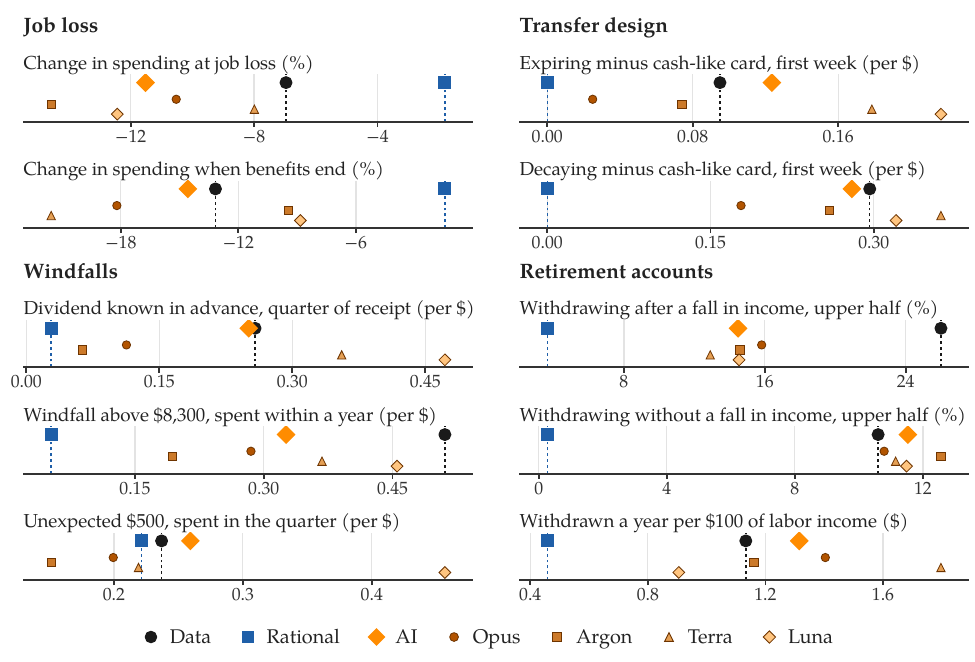}
	\floatnotes{Each row is one statistic of Table~\ref{tab:puzzles}, on its own scale. Small markers: the households of the AI economy that follow each language model.}
\end{figure}

\begin{figure}[!htp]
	\centering
	\caption{Who spends a windfall: Norway.}
	\label{fig:who-norway}
	\includegraphics{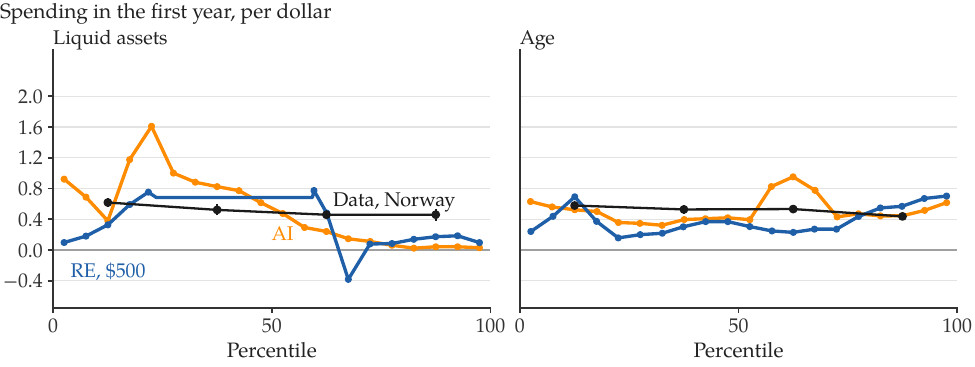}
	\floatnotes{Spending per dollar in the first year after a windfall, by percentile of liquid assets (left) and of age (right). Data: lottery winners in Norway by quartile, \cite{FagerengHolmNatvik2021}, Table 5, with $95\%$ confidence intervals. Both economies: a surprise $\$500$, twenty groups of equal size.}
\end{figure}

\begin{figure}[!htp]
	\centering
	\caption{Who spends a windfall: France.}
	\label{fig:who-france}
	\includegraphics{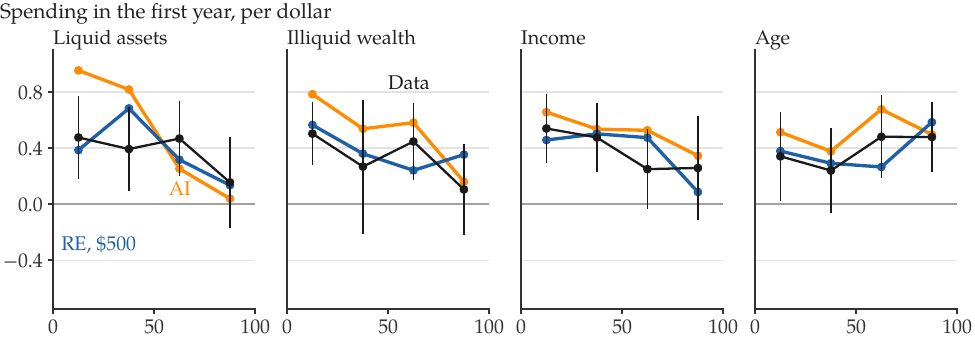}
	\floatnotes{Spending per dollar by quartile of liquid assets, illiquid wealth, income and age. Data: the transfer experiment of \cite{BoehmFizeJaravel2025}, Figure 6: 300 euros on a card, spending over four weeks, with $95\%$ confidence intervals. Both economies: a surprise $\$500$, spending in the first year.}
\end{figure}

\begin{figure}[!htp]
	\centering
	\caption{Who stays hand-to-mouth.}
	\label{fig:htm-persistence}
	\includegraphics{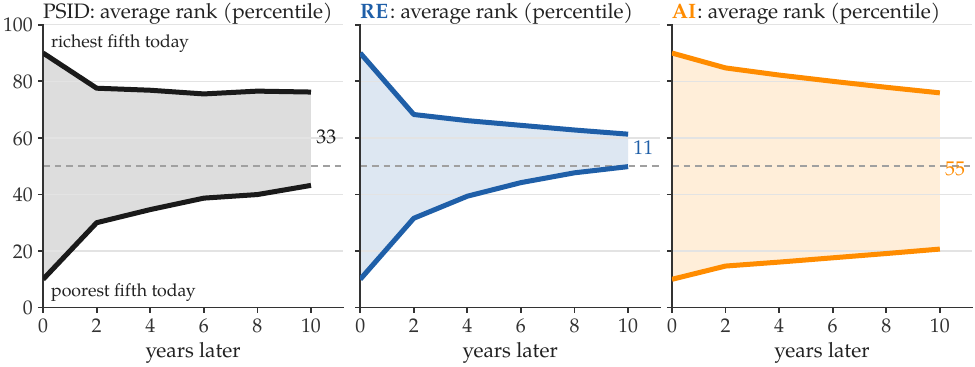}
	\floatnotes{We rank households by their liquid wealth relative to their income in the data (PSID 2011-2023, heads of households and spouses aged $25$ to $59$) and in our two calibrated economies. The panels plot the average percentile rank of today's poorest and richest fifth of households over the following ten years. The annotations to the right indicate the percentile rank distance between the two groups after ten years.}
\end{figure}

\clearpage

\end{document}